\documentclass[11pt]{article}

\usepackage[hmargin=1in,vmargin=0.9in]{geometry}

\usepackage{amsmath,amssymb,amsthm}
\usepackage{upgreek}
\usepackage{graphicx}
\usepackage{placeins}
\usepackage{float}
\usepackage{quantikz}
\usepackage{needspace}
\usepackage[numbers,sort&compress,super]{natbib}
\usepackage{subfiles}
\usepackage{xr-hyper}
\usepackage[hidelinks]{hyperref}

\providecommand{\ket}[1]{\lvert#1\rangle}

\newcommand{\bu}{\mathbf u}
\newcommand{\bv}{\mathbf v}
\newcommand{\bw}{\mathbf w}
\newcommand{\bx}{\mathbf x}
\newcommand{\bth}{\boldsymbol{\uptheta}}
\newcommand{\At}{\widetilde{\mathcal A}}
\newcommand{\correspondence}{}
\renewcommand{\correspondence}{\\[0.3em]\small Correspondence: \href{mailto:boris.arseniev@skoltech.ru}{boris.arseniev@skoltech.ru}}
\newtheorem{theorem}{Theorem}

\newcommand{\panelhead}{\makebox[0.5\linewidth][l]{\hspace{0.03\linewidth}\textbf{a}}\makebox[0.5\linewidth][l]{\hspace{0.03\linewidth}\textbf{b}}\par}

\title{Variational restarts for quantum Carleman simulation beyond the
local convergence horizon}
\author{Boris Arseniev\textsuperscript{1}, Zakhar Sayapin\textsuperscript{1},
  Quentin Vanhaelen\textsuperscript{2}, and Igor Zacharov\textsuperscript{1}\\[0.35em]
  \small \textsuperscript{1}Skolkovo Institute of Science and Technology (Skoltech), Moscow, Russia\\
  \small \textsuperscript{2}Higher School of Economics (HSE), Moscow, Russia\correspondence}
\date{}

\begin{document}

\maketitle

\begin{abstract}
Carleman linearization maps nonlinear differential equations onto a higher-dimensional linear system, but finite-order truncation restricts accurate evolution to a bounded time interval. We introduce a variational restart protocol that extends quantum Carleman simulation beyond this horizon. Each segment evolves under a fixed Carleman generator; at each checkpoint a parameterized preparation circuit is fitted to the evolved solution state, and the measured norm and relative phase rebuild the tensor hierarchy for the next segment. At fixed system dimension and truncation degree, the lifted register has bounded width. We derive two conditional bounds that propagate truncation, evolution and transfer errors across checkpoints. In a two-component benchmark, restarts extend accurate evolution beyond the initial horizon and keep errors bounded under contractive dynamics. A 1,024-component cascade tests repeated variational restarts, and a size sweep identifies cases in which a compact preparation circuit reaches a downstream error target with fewer accepted shots than positivity-aware tomography.
\end{abstract}

\section*{Introduction}

Quadratic ordinary differential equations (ODEs) arise in models of
chemical kinetics, reaction--diffusion processes and other physical
phenomena. For a state \(\bu(t)\in\mathbb C^d\) with \(d\) components,
let \(A_1:\mathbb C^d\to\mathbb C^d\) and
\(A_2:\mathbb C^{d^2}\to\mathbb C^d\) be time-independent linear
operators. The ODE is
\begin{equation}
  \dot\bu = A_1\bu + A_2(\bu\otimes\bu),
  \label{eq:quadratic-ode}
\end{equation}
as in Refs.~\citenum{kowalski1991nonlinear,akiba2023carleman,feinberg2019foundations}.
Carleman linearization maps Eq.~\eqref{eq:quadratic-ode} to an infinite linear
hierarchy, enabling the use of quantum algorithms for linear differential
equations.\cite{carleman1932,kowalski1991nonlinear,engel2021linear} In this embedding, the
first block is the physical state \(\bu\) and the higher blocks are its tensor
powers \(\bu^{\otimes k}\), with the derivative of the degree-\(k\) block
depending on degrees \(k\) and \(k+1\). Truncating the hierarchy at a finite
degree \(N\) yields a closed linear system that a quantum linear solver can
integrate to approximate the physical state in the first
block,\cite{liu2021efficient,krovi2023improved} with higher-order solvers and
rescaling further reducing the evolution cost.\cite{costa2025further}

The truncation error can be controlled over a time interval that depends on
the state \(\bv\) at the start of the segment and the operators \(A_1,A_2\). For example, the
bound of Forets and Pouly\cite{forets2017explicit} guarantees geometric
decay in the retained degree \(N\) for any fixed evolution time \(h\) below
the sufficient horizon
\begin{equation}
  h_{\max} = \frac{1}{\|A_1\|_\infty}\ln\!\left(1 + \frac{\|A_1\|_\infty}{\|\bv\|_\infty\|A_2\|_\infty}\right),
  \label{eq:carleman-horizon}
\end{equation}
where the matrix infinity norms are induced by the vector infinity norm.
When \(\|A_1\|_\infty=0\) and \(\|\bv\|_\infty\|A_2\|_\infty>0\),
the limit as \(\|A_1\|_\infty\to0^+\) is \(h_{\max}=(\|\bv\|_\infty\|A_2\|_\infty)^{-1}\).
If \(\|\bv\|_\infty\|A_2\|_\infty=0\), the horizon is infinite.
For the numerical experiments we use the Euclidean truncation bound
(see Eq.~\eqref{eq:euclidean-restart-horizon}). We write \(\|\cdot\|_2\)
for the Euclidean vector norm and its induced spectral matrix norm. The Euclidean norm matches amplitude normalization and the norm recovered from quantum
measurement probabilities, so we can express truncation, circuit
and transfer errors in the same norm. The bound also uses the
logarithmic norm \(\mu_2(A_1)=\lambda_{\max}((A_1+A_1^\dagger)/2)\),
where \(\lambda_{\max}\) denotes the largest eigenvalue. This norm tracks growth under the
linear flow and can account for damping.\cite{soderlind2006logarithmic}
Beyond its horizon, a bound of this kind gives no truncation guarantee.
The finite hierarchy is closed by dropping the degree-\(N+1\) term from
the degree-\(N\) equation. The resulting mismatch with the exact tensor
powers can propagate from higher degrees into the physical block.
Rebuilding the hierarchy from the computed first block restores consistency
among the retained blocks. The local truncation bound then applies to
sufficiently short steps from that computed input. Perturbation growth
relative to the original trajectory determines how earlier errors carry over.
In a quantum simulation, the normalized first block is available as a
quantum state. Preparing its tensor powers with the correct relative
weights and phases requires a way to reproduce the state and recover its
scale. This raises two questions. How can we prepare the next Carleman
input from the evolved first block? How do errors accumulate across repeated
restarts?

Several approaches extend the useful evolution interval. Endo and Takahashi update the local expansion pivot by approximate state tomography,\cite{endo2026divergence} while Novikau and Joseph construct piecewise Carleman embeddings by switching among local charts.\cite{novikau2025globalizing} A shifted pivot combined with a Lyapunov-weighted stability analysis can establish long-time convergence for suitable stable dynamics,\cite{wang2026pivot} and Br\"ustle and Wiebe give a coherent algorithm for norm-preserving nonlinear systems whose required truncation degree grows with the simulation horizon.\cite{brustle2025quantum} Wu, Wang, and Li relax the dissipativity requirement for a single Carleman evolution,\cite{wu2025quantum} and Zhu et al.\ cure the divergence beyond the horizon by analytical continuation.\cite{zhu2026fixing} Pandita et al.\ develop coherent Dyson--Carleman circuits for viscous
fluid equations and characterize truncation divergence and postselection
limits in that setting.\cite{pandita2026dyson}

Variational quantum linear solvers have also been applied to Carleman
systems. Liu and Wang group measurements for a Duffing-equation solver,
while Demirdjian et al.\ use multigrid warm starts to solve a
Carleman-linearized Burgers equation.\cite{liu2026measurement,demirdjian2026scalable}
Variational quantum differential equation solvers can also fit a circuit
against an ODE residual.\cite{lubasch2020variational,kyriienko2021solving}
Our protocol uses a linear solver for each segment with a fixed Carleman
generator. At each checkpoint, overlap fitting converts the evolved
state into a reusable preparation circuit for the next segment.

In addition to keeping the evolution generator fixed, restarting at a small, fixed truncation degree \(N\) keeps the circuit width bounded. For a \(d\)-component system, a single state register requires \(n = \lceil\log_2 d\rceil\) data qubits, so the \(N\)-degree Carleman input uses \(N(n+1)\) data and label qubits (plus evolution ancillas), avoiding the growing register count required to extend a single-segment simulation by increasing \(N\). Meanwhile, the variational fitting acts on a single \(n\)-qubit preparation circuit. Even though the total qubit count also includes the ancillas required by the linear evolution and readout, keeping both the register width and the parameterized ansatz compact provides a concrete path toward testing Carleman simulation on physical quantum hardware.

While compressing the checkpoint state keeps the circuit width small, each variational fit and readout introduces a local approximation error whose impact over many restarts depends on the stability of the ODE. We prove a conditional endpoint theorem that combines the truncation, circuit, and transfer allowances with a bound on perturbation growth along the reference solution. Under contraction, errors from earlier restarts carry less weight, and a fixed local tolerance can suffice for a fixed global target. We also derive a componentwise bound for any fixed truncation degree using the polynomial map implemented by each segment. For the two-component circuit, this bound resolves how errors pass between the two variables. Both guarantees specify what happens when the local allowances hold; their practical usefulness depends on how reliably those allowances can be met under finite sampling.

We introduce a checkpoint protocol that evolves a fixed-order hierarchy with a newly fitted preparation record at each restart. We derive conditional checkpoint error bounds and evaluate them on a two-component gate-level benchmark with an analytic solution. We test a compact 10-qubit preparation circuit on repeated restarts of a 1,024-component cascade and compare single-restart overlap fitting with positivity-aware tomography across system sizes and accepted-shot budgets.

\section*{Results}

\subsection*{Variational restart}

Each segment uses the same Carleman generator. At each checkpoint a fitted
preparation circuit, the endpoint norm and the phase relative to the fit
specify the new input hierarchy. Write \(0=t_0<t_1<\cdots<t_M=T\), with segment \(j\) running from
\(t_j\) to \(t_{j+1}\), for \(j=0,\ldots,M-1\), and
\(h_j=t_{j+1}-t_j\). The exact solution at checkpoint
\(t_j\), for \(j=0,\ldots,M\), is
\(\bu(t_j)\). The numerical state \(\bu_j\) at that checkpoint
is specified by the classical record \((r_j,\alpha_j,\bth_j)\):
\[
  \bu_j=r_j e^{i\alpha_j}U(\bth_j)\ket{0^n}.
\]
Here \(\bth_j\) is the vector of preparation angles,
\(\ket{\phi(\bth)}=U(\bth)\ket{0^n}\) denotes the trial unit vector
on \(n\) data qubits, \(r_j=\|\bu_j\|_2\), and
\(e^{i\alpha_j}\) is the overall phase assigned to the prepared vector
in the restart record. The phase gate is applied once per occupied label
qubit, so the degree-\(k\) amplitude carries \(r_j^k e^{ik\alpha_j}\).
This sets the relative phases between tensor degrees. The normalized
preparation below assumes \(r_j>0\). For the homogeneous ODE in
Eq.~\eqref{eq:quadratic-ode}, an exactly zero record stays zero.

\begin{figure}[!htbp]
 \centering
 {\raggedright\textbf{a}\quad Preparation for \(N=2\)\par}
 \smallskip
 \begin{quantikz}[row sep=0.25cm, column sep=0.30cm]
 \lstick{\(q_1:\ket{0}\)} & \qw & \gate{R_y(\vartheta_{j,1})} & \gate{P(\alpha_j)} & \ctrl{2} & \qw & \qw \\
 \lstick{\(q_2:\ket{0}\)} & \gate{X} & \qw & \gate{P(\alpha_j)} & \qw & \ctrl{2} & \qw \\
 \lstick{Data 1: \(\ket{0}\)} & \qw & \qw & \qw & \gate{U(\bth_j)} & \qw & \qw \\
 \lstick{Data 2: \(\ket{0}\)} & \qw & \qw & \qw & \qw & \gate{U(\bth_j)} & \qw
 \end{quantikz}
 \par\smallskip
 {\raggedright\textbf{b}\quad Circuit for testing a candidate state\par}
 \smallskip
 \begin{quantikz}[row sep=0.28cm, column sep=0.40cm]
 \lstick{Evolution ancillas} & \qw & \qw & \gate[4]{V_{h_j}} & \qw & \meter{} \\
 \lstick{Label registers} & \qw & \gate[3]{U_{\Psi_j}} & & \qw & \meter{} \\
 \lstick{Earlier data registers} & \qw & & & \qw & \meter{} \\
 \lstick{Last data register} & \qw & & & \gate{U^\dagger(\bth)} & \meter{}
 \end{quantikz}
 \caption{\textbf{Preparing the tensor powers and testing the fit.}
 All registers start in \(\ket{0}\). \textbf{a}, The unary label states
 \(01\) and \(11\) control one or two applications of \(U(\bth_j)\),
 encoding the degree-one and degree-two blocks, respectively. The rotation
 angle \(\vartheta_{j,1}=2\arctan r_j\) gives the degree-two to degree-one
 amplitude ratio \(\tan(\vartheta_{j,1}/2)=r_j\).
 The phase gate \(P(\alpha_j) = \operatorname{diag}(1, e^{i\alpha_j})\) applies the phase
 once per occupied label qubit. \textbf{b}, After preparation and
 evolution over \(h_j\), \(U^\dagger(\bth)\) maps the trial state
 to the all-zero outcome on the last data register. That outcome
 estimates the trial fidelity conditional on first-block selection.}
 \label{fig:restart-circuits}
\end{figure}
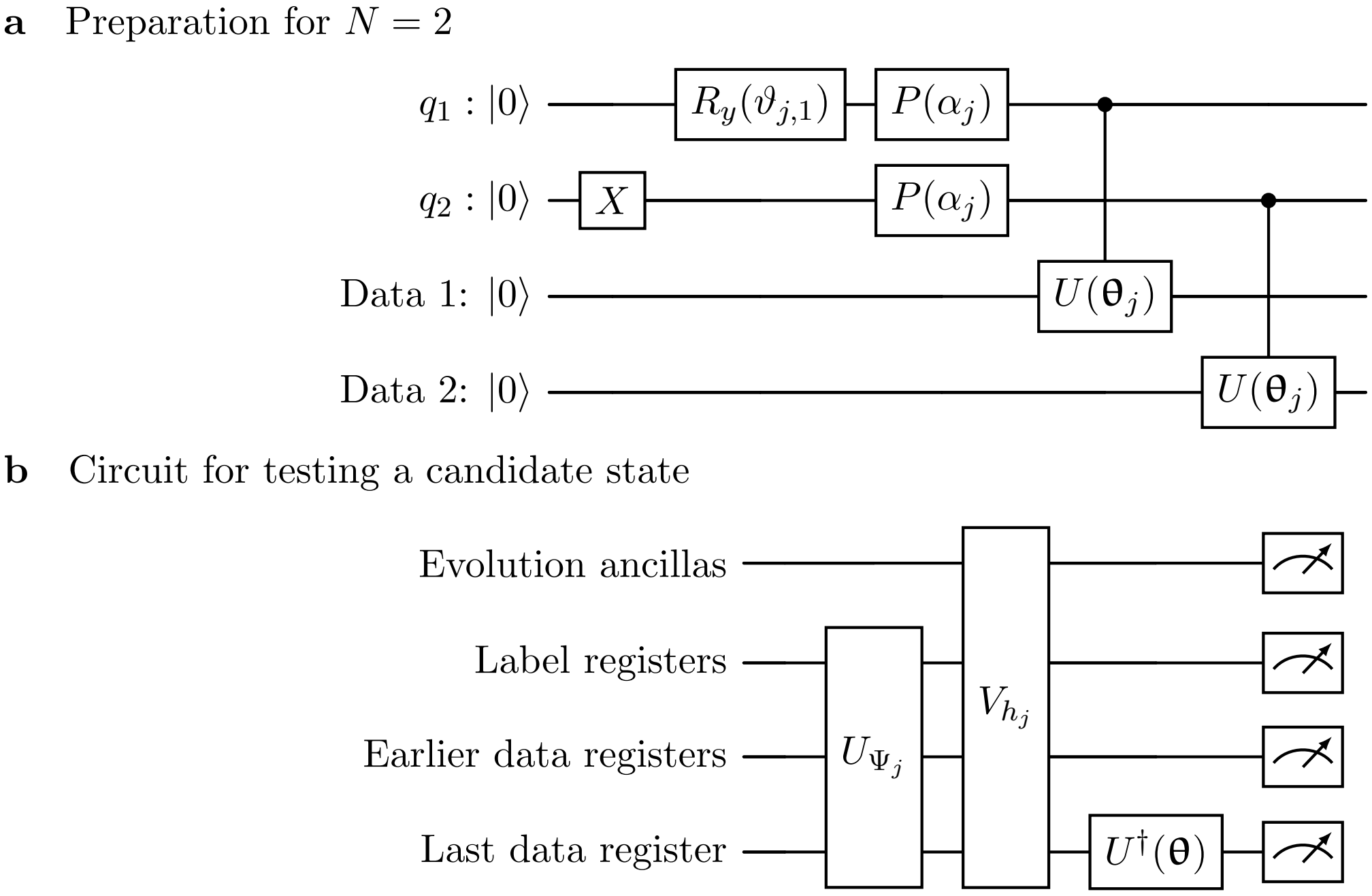

\paragraph{Prepare and evolve.}
The circuit \(U_{\Psi_j}\) prepares the normalized direct sum
\(\mathcal C_N(\bu_j)/\sqrt{Z_j}\), where
\(\mathcal C_N(\bu_j)=\bigoplus_{k=1}^N\bu_j^{\otimes k}\) and
\(Z_j=\sum_{k=1}^N r_j^{2k}\). The degree-\(k\) unary label on qubits \(q_1,\ldots,q_N\) has ones on its last \(k\) qubits
and zeros elsewhere. Each one marks an occupied data register. Figure~\ref{fig:restart-circuits}a shows
\(N=2\), the order used in the long gate-level benchmark. For
\(N>2\), a cascade of controlled rotations allocates amplitude to
the additional labels (Methods~\hyperref[sec:encoding-evolution]{M1}).
We choose \(h_j\) below the local horizon \(H(\bu_j)\) defined in
Eq.~\eqref{eq:euclidean-restart-horizon}.
The circuit \(V_{h_j}\) approximates the truncated propagator by a
linear combination of Hamiltonian simulations (LCHS), encoded in
the all-zero evolution-ancilla block of the circuit
(Methods~\hyperref[sec:encoding-evolution]{M1}).\cite{an2023linear,an2026quantum}

\paragraph{Read out and restart.}
Measure the evolution ancillas and label register. The event that the
ancillas are all zero and the label indicates degree one selects the
physical endpoint. Estimate its probability \(p_j\) by dividing the
number of accepted shots by the number of attempted shots. The
endpoint norm is \(s_j\sqrt{Z_jp_j}\), where \(s_j\) restores the
scale of the encoded evolution (Methods~\hyperref[sec:encoding-evolution]{M1}).
Its estimate supplies \(r_{j+1}\). If the selected endpoint is known to
be exactly zero, the next record can represent zero directly.

To test trial parameters \(\bth\), apply \(U^\dagger(\bth)\) to the
data register holding the selected block before measuring it
(Fig.~\ref{fig:restart-circuits}b). Among accepted shots, the all-zero
fraction, defined for \(p_j>0\), estimates the squared overlap between the normalized endpoint
and \(U(\bth)\ket{0}\). A classical optimizer uses these estimates to
fit \(\bth_{j+1}\). Let \(\ket{\phi}\) be the fitted unit vector and
\(\ket{\psi}\) the normalized endpoint. Interference measurements
estimate \(\arg\langle\phi|\psi\rangle\) when the fitted overlap is
nonzero. This is the angle
\(\alpha_{j+1}\) that aligns the fitted vector with the endpoint.
For the real vectors in the cascade, this correction is the sign
of the real overlap. The resulting record represents \(\bu_{j+1}\)
and supplies the next segment.

\Needspace{9\baselineskip}
\subsection*{Stability of the restarted solution}

At checkpoint \(t_j\), the global error
\(E_j=\|\bu_j-\bu(t_j)\|_2\) is the Euclidean distance between the
computed state and the exact solution from the original initial
condition. To measure the error introduced on a single segment,
start an exact ODE solution from the computed input \(\bu_j\).
Let \(\Phi_h(\bx)\) denote the exact solution after time \(h\) starting
from \(\bx\). The local allowance \(\varepsilon_j\) bounds
\(\|\bu_{j+1}-\Phi_{h_j}(\bu_j)\|_2\). It accounts for truncating
the Carleman hierarchy, implementing the evolution circuit, and
estimating the next restart record.

An error already present at \(t_j\) can grow during the segment even under
exact evolution. We control this growth in the tube of Euclidean radius
\(\sigma\) around the reference trajectory \(\bu(t)\).
If \(J(\bx)\) is the Jacobian of the ODE right-hand side at \(\bx\),
then
\(\mu_2(J(\bx))=\lambda_{\max}((J(\bx)+J(\bx)^\dagger)/2)\)
bounds the instantaneous rate of growth of a perturbation. Here \(\sigma>0\) is fixed.

\Needspace{12\baselineskip}
\begin{theorem}[Error bound at restart checkpoints]
\label{thm:conditional-global-error}
Assume the reference solution exists on \([t_0,t_M]\) and
\(\bu_0=\bu(0)\). Let \(\ell\) be an integrable function on this
interval such that, for almost every \(t\), \(\ell(t)\) bounds
\(\mu_2(J(\bx))\) for every \(\bx\) with \(\|\bx-\bu(t)\|_2\le\sigma\).
Take the local allowances \(\varepsilon_j\) to be nonnegative.
Define the amplification factor
\(L(s,t)=\exp(\int_s^t\ell(v)\,dv)\) and the error envelope
\[
 B_0=0,\qquad B_{j+1}=L(t_j,t_{j+1})B_j+\varepsilon_j.
\]
If each local error satisfies the Euclidean norm bound
\(\|\bu_{j+1}-\Phi_{h_j}(\bu_j)\|_2\le\varepsilon_j\) and
\[
 B_j\sup_{t_j\le t\le t_{j+1}} L(t_j,t)<\sigma\quad(j<M),
 \qquad B_M\le\sigma ,
\]
then \(\|\bu_k-\bu(t_k)\|_2\le B_k\) at every checkpoint
\(t_k\), \(0\le k\le M\).
\end{theorem}

The factor \(L\) determines how much error carries over from the
previous segment. In contractive dynamics, earlier errors have
exponentially less influence. For a fixed step \(h\) and
\(\varepsilon_j\le\varepsilon\), a uniform bound \(\ell(t)\le-c<0\) gives
\(B_k\le\varepsilon/(1-e^{-ch})\) as long as the neighborhood checks hold.
During sustained expansion, the same recurrence assigns greater
weight to earlier errors and can require smaller local allowances.

The supremum checks the largest possible separation during the
exact comparison flow, before the next local error \(\varepsilon_j\)
is applied at \(t_{j+1}\). The strict inequality keeps that flow
inside the neighborhood where the growth estimate applies. The final
condition \(B_M\le\sigma\) places the last checkpoint inside the
certified tube as well; it is not needed for the checkpoint bound
itself, but it keeps the conclusion aligned with the probabilistic
extension below, in which every successful history stays in the tube.
If each local
allowance is met with probability at least \(1-\zeta_j\)
conditional on all earlier allowances being met, and the same tube
checks apply to those histories, all checkpoint bounds hold with
probability at least \(1-\sum_{j=0}^{M-1}\zeta_j\).

Theorem~\ref{thm:conditional-global-error} can be used to set local
accuracy targets before running the circuit. Its inputs are a bound on
the ODE's Jacobian logarithmic norm over a tube containing the reference
trajectory and a scalar local error allowance for each segment. A
uniform bound on a known invariant region can supply the growth
estimate (see the resource estimates below). Once these inputs are
available, evaluating the recurrence takes one scalar update per
segment. The main work is bounding growth over the region and
justifying the local allowances, including transfer. The calculation
requires neither the coefficients of the circuit map nor measured
coordinatewise transfer errors.

Theorem~\ref{thm:component} uses the segment map to track which state
components carry error into the next checkpoint. After restoring the
physical scale, the circuit is linear in the lifted input, so its
first-block output \(\mathcal F_j(\bx)\) before the restart fit is a
polynomial of degree at most \(N\).

\begin{theorem}[Componentwise error bound for truncation degree \(N\)]
\label{thm:component}
Let
\[\mathcal F_j(\bx)=\mathbf c_j+\sum_{k=1}^N A_{j,k}\bx^{\otimes k}\]

be the first-block map of segment \(j=0,\ldots,M-1\) for its chosen step, expressed
in physical units. The constant term accommodates a fixed source. At the reference
checkpoint \(\bx_j=\bu(t_j)\), let \(T_{j,m}\) be the Taylor
coefficient acting on the \(m\)-fold tensor power of an increment
(\(T_{j,m}=D^m\mathcal F_j(\bx_j)/m!\) in tensor form).
Suppose \(\bu_0=\bx_0\) and, componentwise,
\[
 \mathbf d_j\ge|\mathcal F_j(\bx_j)-\bx_{j+1}|,\qquad
 \boldsymbol\Delta_j\ge|\bu_{j+1}-\mathcal F_j(\bu_j)|.
\]
Set
\[
 \mathbf X_0=\mathbf 0,\qquad
 \mathbf X_{j+1}=\mathbf d_j+\boldsymbol\Delta_j+
 \sum_{m=1}^N |T_{j,m}|\,\mathbf X_j^{\otimes m}.
\]
Then \(|\bu_j-\bx_j|\le\mathbf X_j\) componentwise for
\(j=0,\ldots,M\), and
\(E_j\le\|\mathbf X_j\|_2\). All absolute values are taken entrywise.
\end{theorem}

For \(N=2\) with zero constant term, write \(\mathcal F_j(\bx)=D_j\bx+Q_j(\bx\otimes\bx)\).
In the recurrence, \(T_{j,1}=D\mathcal F_j(\bx_j)\) is
the Jacobian and we use \(T_{j,2}=Q_j\) as the tensor representation
of the quadratic term. A Euclidean transfer allowance \(\delta_j\)
gives \(\boldsymbol\Delta_j=\delta_j\mathbf1\), where \(\mathbf1\) is
the \(d\)-component all-ones vector, because the
magnitude of each coordinate is bounded by the Euclidean norm.
The reference defect \(\mathbf d_j\) includes truncation and circuit
implementation error incurred from the exact input. If the map is
available only with a numerical discrepancy bound on a neighborhood,
that bound can be added to the recurrence and its neighborhood
checked along the way (Methods~\hyperref[sec:local-budgets]{M2} and Supplementary Section~\ref{sec:S5}).

To evaluate Theorem~\ref{thm:component}, one needs the reference
checkpoints, the defect of the segment map at those checkpoints, bounds
on its Taylor coefficients, and componentwise bounds on the discrepancy
between the map output and the next restart state. This is practical for
a small map that can be extracted from the circuit or for a structured
map whose Taylor terms can be bounded without forming full tensors.
A dense coefficient array for degree \(m\) can contain
\(d^{m+1}\) entries. If map extraction or coefficient bounds are
unavailable, the scalar ODE-flow theorem remains applicable whenever
its own growth and local-error inputs can be bounded.

\subsection*{Resource estimates before simulation}

For an incoming state \(\bv\), let \(q_{\bv}=\|\bv\|_2\|A_2\|_2\)
and \(\mu=\mu_2(A_1)\). The sufficient local Carleman horizon
\(H(\bv)\) is the first step length at which the geometric
truncation factor \(\rho=q_{\bv}\int_0^h e^{\mu s}\,ds\)
reaches one (Methods~\hyperref[sec:encoding-evolution]{M1} and Supplementary Section~\ref{sec:S1}). Solving for
that step length gives
\begin{equation}
 H(\bv)=
 \begin{cases}
  \mu^{-1}\log(1+\mu/q_{\bv}), &
    q_{\bv}>0,\ \mu\ne0,\ \mu>-q_{\bv},\\
  1/q_{\bv}, & q_{\bv}>0,\ \mu=0,\\
  \infty, & q_{\bv}=0\ \text{or}\ \mu\le -q_{\bv}.
 \end{cases}
 \label{eq:euclidean-restart-horizon}
\end{equation}
For steps shorter than this horizon, the truncation bound decreases
geometrically with the retained degree. The ODE coefficients, a bound
on the state norm, and the final error target determine a candidate
step size and truncation degree. For example, suppose \(r_{\rm in}\) bounds the norm of
every admissible restart input. It can be obtained from an
invariant set containing the initial state or from a bound on the
reference trajectory enlarged by the tube radius. Choose a step
limit \(h_{\rm lim}\) so that
\[
 r_{\rm in}\|A_2\|_2\int_0^{h_{\rm lim}} e^{\mu_2(A_1)s}\,ds
 \le \rho_0<1 .
\]
This step limit gives the same geometric truncation margin at every
admissible restart. It lets us choose a single degree \(N\) and reuse
the same evolution circuit at each step when its length and
implementation settings are fixed. Once \(r_{\rm in}\) and the
coefficient norms are bounded, finding the step limit is a scalar
calculation: the left-hand side increases with \(h_{\rm lim}\) when
\(r_{\rm in}\|A_2\|_2>0\). Evaluate it at \(T\) first. If it already
satisfies the inequality, take \(h_{\rm lim}=T\); otherwise solve for equality
on \((0,T)\) by bisection. The integral is \(h_{\rm lim}\) for
\(\mu_2(A_1)=0\) and otherwise equals
\((e^{\mu_2(A_1)h_{\rm lim}}-1)/\mu_2(A_1)\).
The problem-dependent work is obtaining a useful uniform input bound.
An overly conservative \(r_{\rm in}\) can force extra restarts, so
this calculation gives a sufficient step limit.
Then use \(M=\lceil T/h_{\rm lim}\rceil\) equal steps of length \(h=T/M\).
To aim for absolute endpoint error \(\epsilon\), take a uniform
upper bound \(\ell_*\) on the Jacobian logarithmic norm in the
tube of Theorem~\ref{thm:conditional-global-error}. Its recurrence
allows the local allocation
\[
 \epsilon_{\mathrm{loc}}
   =\frac{\epsilon}{\sum_{m=0}^{M-1}e^{\ell_*mh}},
\]
provided the tube checks also hold. For example, to spend one
third of this allowance on truncation, choose \(N\) so that
\(r_{\rm in}e^{\mu_2(A_1)h}\rho_0^N/(1-\rho_0)
\le \epsilon_{\mathrm{loc}}/3\).
A fixed convergence margin gives logarithmic growth of \(N\) as
the local tolerance tightens. The remaining allowance sets the
evolution and transfer precision (Methods~\hyperref[sec:local-budgets]{M2}).

For this \(N\), the input occupies \(N(\lceil\log_2 d\rceil+1)\)
data and label qubits. The oracle implementation adds reusable
coefficient workspace, \(O(N+\log(2J))\) qubits for routing and
the \(J\)-node quadrature, and one qubit for phase readout.
For time-independent LCHS with kernel exponent \(1/2\), the
coefficient-oracle query count over \emph{one execution of each
segment} is
\[
 O\bigl(N\Lambda T \mathcal L^2+M\mathcal L\bigr), \qquad
 \mathcal L=\log(1/\epsilon_{\mathrm{ev}}),
\]
using a common normalized block-encoding tolerance
\(\epsilon_{\mathrm{ev}}\le 1/2\).\cite{an2026quantum}
The normalization \(\Lambda\) sums the coefficient-oracle
normalizations \(\lambda_1,\lambda_2\) for \(A_1,A_2\), respectively,
and the shift contribution
\(\max(0,\mu_2(A_1)+\|A_2\|_2)\). To choose \(\epsilon_{\mathrm{ev}}\)
from a physical circuit error allowance, also bound the restoring
factor \(s_j\sqrt{Z_j}\) over the admissible inputs. The gate
estimate uses the implementation costs of the coefficient oracles
and the ansatz. Each generator query adds
\(O(N(\lceil\log_2 d\rceil+\log(2N)))\) routing gates, and each
attempt uses at most \(N+1\) ansatz calls in the required controlled
or inverse forms. A local ansatz with \(D\) layers of \(O(\log d)\)
gates contributes \(O(ND\log d)\) gates per attempted execution
under this control-cost model (Supplementary Section~\ref{sec:S6}).

With an attempt cap \(R\) per segment, the full-run query count
is \(O(R(N\Lambda T\mathcal L^2+M\mathcal L))\). Estimating \(R\) before running
requires a lower bound \(p_*\) on
first-block acceptance, a lower bound \(F_*\) on fitted fidelity
for phase readout, and an evaluation cap \(K\) for an optimizer
that reaches the prescribed fit accuracy. For instance,
a lower bound \(r_{\min}\) on the restored endpoint norm and an upper
bound \(s_{\max}\) on the restoring circuit factor give
\(p_*=r_{\min}^2/[s_{\max}^2\sum_{k=1}^N r_{\rm in}^{2k}]\).
At fixed local precision and fixed whole-run confidence,
the sufficient attempt cap grows logarithmically in \(M\)
when \(p_*,F_*,K\) are uniform. Supplementary Section~\ref{sec:S6} gives
the cap as a function of the measurement precisions and the
gate total across all attempts. The accuracy requirement can
be the dominant cost. For bounded endpoint norms, a generic
additive overlap estimator at precision
\(\Theta(\epsilon_{\mathrm{loc}}^2)\) incurs a fidelity-sampling
factor proportional to \(\epsilon_{\mathrm{loc}}^{-4}\), by
standard concentration bounds.\cite{boucheron2013concentration,mitzenmacher2017probability}
A contracting tube can sustain a fixed local tolerance as \(T\)
grows while the tube and uniform resource bounds hold. With a
neutral growth bound, the same allocation tightens the tolerance
to \(\epsilon/M\). The oracle model and optimizer guarantee are
additional inputs to these estimates.

\subsection*{Circuit verification beyond the initial horizon}

\paragraph{Projected-map comparison.}
We test whether rebuilding the tensor powers improves accuracy
using the same segment propagator in both runs. The test system is
\[
 \dot a=a-a^2,\qquad \dot b=-b+\tfrac14 ab,\qquad
 (a(0),b(0))=(3e^{i\pi/4}/4,1/4).
\]
We use the analytic solution as the reference. The Euclidean
logarithmic-norm horizon in Eq.~\eqref{eq:euclidean-restart-horizon}
is \(0.818\) for the initial state.
At \(T=1.5\), the absolute error with five retained degrees is
\(1.81\times10^{-4}\) when we rebuild the tensor powers at each
checkpoint. Carrying the full truncated vector forward with the same
evolution map gives an error of \(1.20\times10^2\)
(Supplementary Fig.~\ref{fig:S1}).

\paragraph{Gate-level simulation.}
We simulate 192 steps of length \(0.0625\) with degrees one and two
to reach \(T=12\), about fifteen times the initial Carleman horizon. We check the fixed step against the local horizon
in Eq.~\eqref{eq:euclidean-restart-horizon}. Evolution uses 12 qubits
and 2,178 Qiskit
instructions before elementary-gate decomposition. The phase-readout
circuit uses 13 qubits including its control (Supplementary
Section~\ref{sec:S2}). This test uses statevector-derived preparation angles
and exact circuit probabilities for norm and phase readout.
These values specify the next input without running a variational
optimizer or drawing measurement samples.

\begin{figure}[!htbp]
 \centering
 \panelhead
 \includegraphics[width=\linewidth]{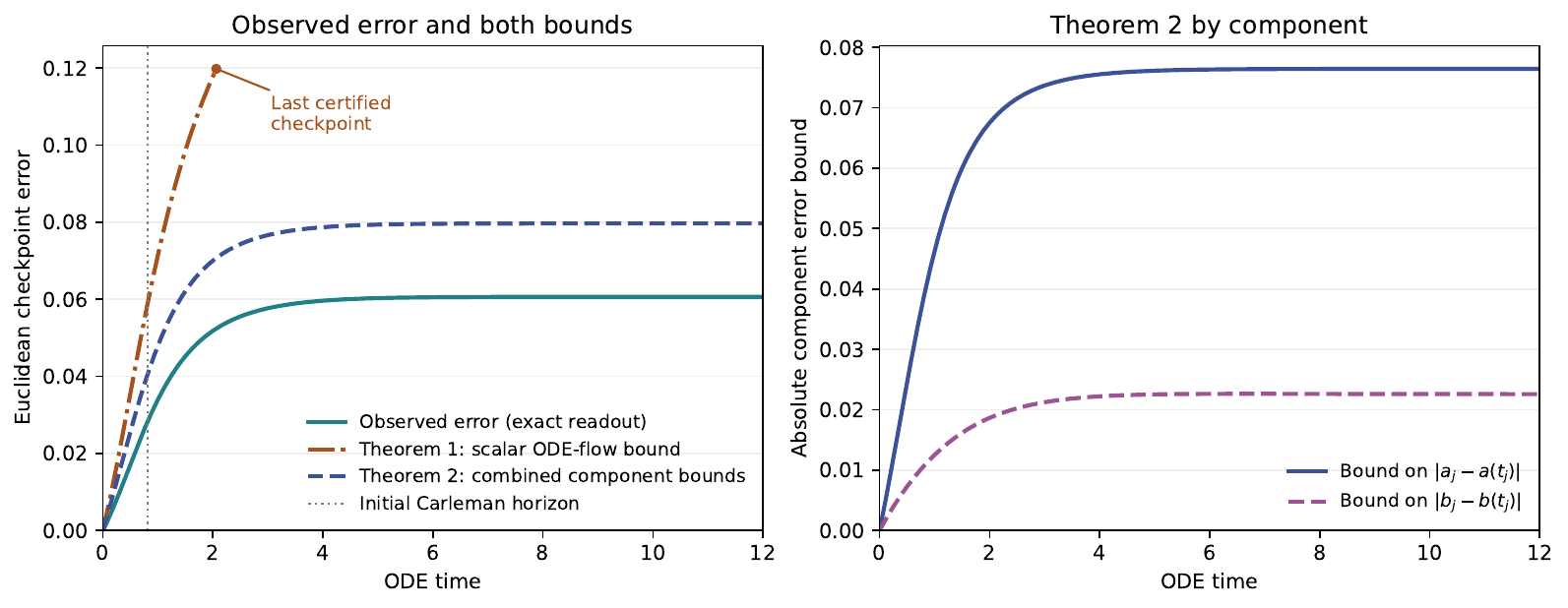}
 \caption{\textbf{Checkpoint error and two conditional bounds.}
 \textbf{a}, Observed Euclidean error for 192 statevector segments
 with exact readout. Both theorem curves allow a Euclidean transfer
 error of \(10^{-3}\) per restart. The dot on the scalar ODE-flow
 bound (Theorem~\ref{thm:conditional-global-error}) marks its last
 certified checkpoint. The vertical dotted line marks the initial
 Carleman horizon. \textbf{b}, Theorem~\ref{thm:component} bounds
 the magnitudes of the \(a\) and \(b\) errors separately. Their
 Euclidean combination, rounded upward, gives the dashed bound in
 panel a through \(T=12\). Both envelopes are conditional on the
stated allowances and floating-point margins.}
 \label{fig:circuit-restart}
\end{figure}

Figure~\ref{fig:circuit-restart}a compares the observed checkpoint
error with two conditional bounds on that error. Both budgets allow
a Euclidean transfer error of \(10^{-3}\) per restart.
Theorem~\ref{thm:conditional-global-error} propagates separate
truncation, circuit and transfer allowances using the logarithmic
norm on a radius-\(0.12\) tube. With the stated numerical allowances, its last certified checkpoint is
\(t=2.0625\). At the next checkpoint (\(t=2.125\)), the scalar
envelope exceeds \(0.12\), so the certification stops.

For Theorem~\ref{thm:component}, we extract the circuit's quadratic
first-block map and evaluate its one-step defect and Taylor
coefficients at the analytic checkpoints. We add a separate
allowance for the difference between the extracted and implemented
maps, valid within \(0.12\) of each analytic input. The propagated
error envelope stays inside that radius through \(T=12\).
The statevector trajectory uses exact readout and its maximum
observed transfer error is
\(6.8\times10^{-16}\).

The componentwise envelope has a maximum of \(0.07971\) through
\(T=12\), and the observed error peaks at \(0.06067\). Panel b shows
that the \(a\) error dominates the envelope while the \(b\) error
remains small. On the same radius-\(0.12\) neighborhood, the numerical
lower bound on the probability of selecting the first block is
\(0.12755\). The smallest observed probability on the simulated
trajectory is \(0.26071\) (Supplementary Fig.~\ref{fig:S2}b).
Supplementary Fig.~\ref{fig:S2}a shows the segmentwise
logarithmic-norm bounds used for the scalar envelope.

\subsection*{Variational fitting and restart in a 1,024-component cascade}

\begin{figure}[!htbp]
 \centering
 \includegraphics[width=\linewidth]{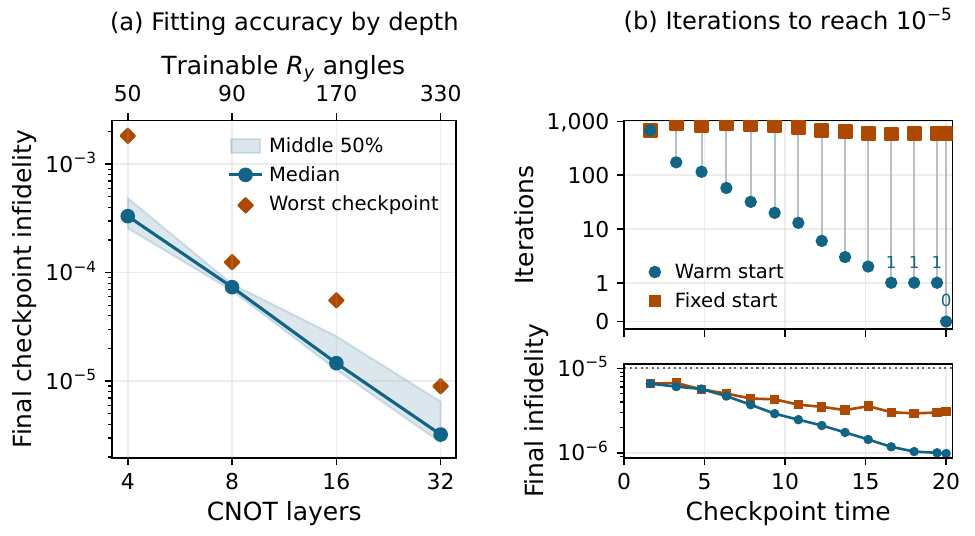}
 \caption{\textbf{Variational fitting on common cascade targets.}
 \textbf{a}, Final checkpoint infidelity versus CNOT layers. The line
 gives the median, the band the middle 50\%, and the diamonds the
 worst checkpoint across the 14 fitted checkpoints. \textbf{b}, First
 iteration reaching \(10^{-5}\) under a cap of 2,000 iterations
 (upper subplot) and final infidelity (lower subplot), both plotted
 against checkpoint time.}
 \label{fig:variational-fitting}
\end{figure}

The two-component example verifies the evolution and readout
circuits. Its normalized state fits on one qubit and can be
prepared directly from two amplitudes. To test variational
fitting on a larger register, we use an open cascade with
\(d=1{,}024\) concentrations and source, decay, and pairwise
transfer terms:
\begin{equation}
 \dot u_i=s_i-g_i u_i-\beta_i u_i u_{i+1}
                    +\delta_i u_{i-2}u_{i-1},
 \qquad i=1,\ldots,d .
 \label{eq:cascade-main}
\end{equation}
Terms with indices outside \(1,\ldots,d\) are omitted. The source
is \(s_i=10 w_i/\sum_k w_k\), with \(w_i=e^{-2(i-1)/(d-1)}\).
The decay and transfer rates are
\(g_i=0.10(1+\log i/\log d)\),
\(\beta_i=0.10(1+\log(i+2)/\log d)\), and
\(\delta_i=0.05(1+\log i/\log d)\).
We start from
\(u_i(0)=(51.2/d)[1+0.25\cos(2\pi x_i)+0.15\sin(14\pi x_i)]\),
where \(x_i=(i-1)/d\), and evolve to \(T=20\).
We represent the source in the linear operator by augmenting the evolution
state to \((1,\bu_j)\). For the common targets in
Fig.~\ref{fig:variational-fitting}, we apply Eq.~\eqref{eq:euclidean-restart-horizon}
to the augmented state and fit only the 1,024 physical components
with a ten-qubit circuit.
The fifth tensor degree of the augmented evolution alone has \(1025^5>10^{15}\) coordinates, making a
statevector simulation of the full LCHS circuit impractical.
We evaluate the first block with a sparse classical recurrence
that avoids forming the tensor powers (Methods~\hyperref[sec:numerical-protocols]{M3}).
We first compare fits on common targets and then feed each fitted
state into the next segment.

First, we compare circuits and optimizer starting points on the
same set of target states. We obtain these targets by restarting
directly from the full computed first-block vector at every boundary.
We measure fit quality by infidelity, one minus the squared overlap
between the normalized target state and the state produced by the
preparation circuit. With a cap of 1,000 iterations per fit, increasing the
circuit from 4 to 32 controlled-NOT (CNOT) layers lowers the median final
infidelity from \(3.32\times10^{-4}\) to \(3.22\times10^{-6}\).
The 32-layer circuit uses 330 adjustable rotation angles.

We then use that circuit to compare two ways to start the optimizer.
A warm start uses the previous checkpoint's fitted angles. A fixed
start uses the angles calibrated on the initial state at every checkpoint.
Over the 13 checkpoints after the first, the fit reaches
\(10^{-5}\) infidelity in a median of 6 iterations with warm starts
and 689 with fixed starts (Fig.~\ref{fig:variational-fitting}b).
Both starting strategies use exact overlaps and gradients.
Warm starts exploit the similarity of consecutive targets as this
cascade approaches a steady state. The reference state at \(T=20\) is
within about \(1.6\%\) of the numerical steady state in relative
Euclidean norm. A zero in Fig.~\ref{fig:variational-fitting}b
means the initial angles already meet the \(10^{-5}\) threshold,
so no updates are needed to reach it.

\begin{figure}[!htbp]
 \centering
 \includegraphics[width=0.79\linewidth]{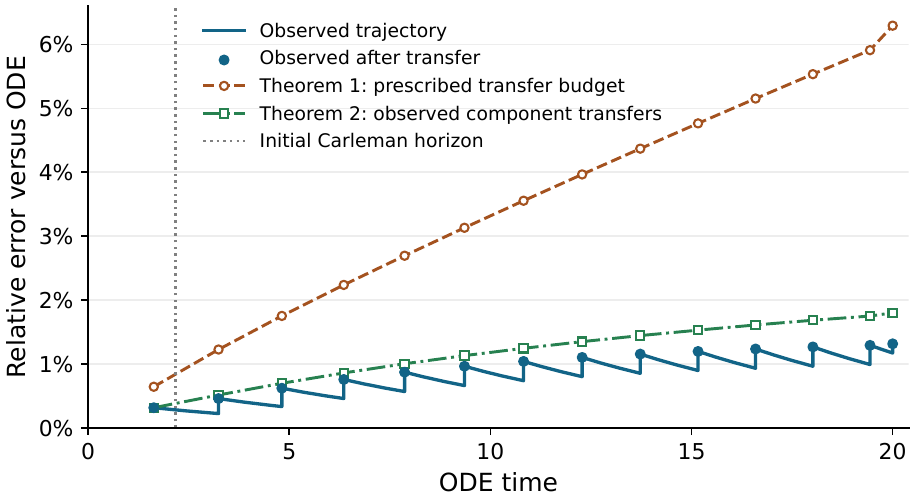}
 \caption{\textbf{Closed-loop cascade and checkpoint error bounds.}
 The blue curve shows the relative ODE error with exact-overlap
 fitting. Filled circles mark the outgoing fitted states.
 Orange open circles show \(B_j/\|\bu(t_j)\|_2\) from
 Theorem~\ref{thm:conditional-global-error} with the prescribed
 budget in Eq.~\eqref{eq:cascade-local-budget}. Green open
 squares show \(\|\mathbf X_j\|_2/\|\bu(t_j)\|_2\) from
 Theorem~\ref{thm:component} using the observed componentwise
 transfer errors. Lines connect the bound values at checkpoints.
 The dotted vertical line marks the initial sufficient Carleman horizon
 computed from the augmented cascade input.}
 \label{fig:closed-loop-restart}
\end{figure}

In the closed-loop run, we fit the circuit to each segment endpoint,
restore the target norm and the sign of the overlap, and compute
the next segment from the resulting state. Each fit therefore changes
the target of the next fit.
The 32-layer circuit meets the \(10^{-5}\) infidelity target at
all 14 fitted checkpoints. Against an independently integrated ODE
reference, the relative error at \(T=20\) is \(1.32\%\) with fitted
restarts and \(3.6\times10^{-9}\) with full-vector restarts.
Figure~\ref{fig:closed-loop-restart} applies
Theorem~\ref{thm:conditional-global-error} to this cascade.
The dotted vertical marker shows the initial sufficient Carleman horizon
computed from the augmented cascade input. We use
Eq.~\eqref{eq:euclidean-restart-horizon} at each restart to choose
subsequent segment lengths. The plotted bound is \(B_j/\|\bu(t_j)\|_2\), with the same recurrence
\(B_{j+1}=L(t_j,t_{j+1})B_j+\varepsilon_j\) and \(B_0=0\).
Let \(C_j\) bound the truncation error and \(\bar r_j\) bound the norm
of the Carleman endpoint before fitting. With exact norm and sign,
the transfer allowance \(D_j^{\rm tr}\) is the fit contribution below.
The local budget is
\begin{equation}
 \varepsilon_j=C_j+\bar r_j\sqrt{2(1-\sqrt{1-10^{-5}})}.
 \label{eq:cascade-local-budget}
\end{equation}
The geometric degree-five tail supplies \(C_j\). The second term converts the fit tolerance into
a Euclidean transfer allowance when the norm and sign are exact.
Supplementary Section~\ref{sec:S7} gives \(C_j\), \(\bar r_j\), and the
logarithmic-norm bound used in \(L\). Figure~\ref{fig:closed-loop-restart} also applies
Theorem~\ref{thm:component} to the degree-five cascade map.
A sparse positive recurrence bounds the Taylor terms without storing
the full tensors (Supplementary Section~\ref{sec:S7}). For this check we
use the observed magnitude of the transfer error in each component.
At \(T=20\), the observed relative error is \(1.32\%\), the
Theorem~\ref{thm:conditional-global-error} bound is \(6.29\%\),
and the componentwise bound using observed transfers is \(1.80\%\).
The last value is an a posteriori bound for this run. Its smaller
value reflects a calculation supplied with observed coordinatewise
errors. Assigning
the prescribed Euclidean transfer allowance to every coordinate
instead gives a componentwise envelope of \(94.49\%\) at \(T=20\).
Both plotted envelopes budget truncation and transfer error.
Numerical integration error is outside these budgets.

\subsection*{Downstream error across system sizes and shot budgets}

We test single-restart accuracy as the cascade grows from \(4\) to
\(16{,}384\) physical components in powers of two. At every size,
we use the same four-layer circuit architecture with
\(\log_2 d\) qubits. The common checkpoint sequence for each size
comes from classical Carleman evolution with full-vector restarts and
step lengths based on Eq.~\eqref{eq:euclidean-restart-horizon}.
Each reconstructed state supplies the input to one follow-on
segment, whose endpoint we compare with the direct ODE solution.
All reconstructions use the exact target norm and fix the overall
sign by overlap with the positive uniform state.

We compare parameter-shift fitting\cite{schuld2019gradients} with
positivity-aware tomography at \(10^3\), \(10^4\), and \(10^5\)
accepted first-block shots per checkpoint. Both methods carry
forward their own previous reconstruction as an optimizer seed
or tomography prior. All fidelity probes and candidate-selection
shots count toward the fitting budget. Tomography estimates
nonnegative amplitudes as square roots of smoothed basis
frequencies. A separate exact-overlap fit uses the same ansatz
and provides a reference for fitting without sampling noise
(Methods~\hyperref[sec:numerical-protocols]{M3} and Supplementary Section~\ref{sec:S7}).

\begin{figure}[!htbp]
 \centering
 \includegraphics[width=\linewidth]{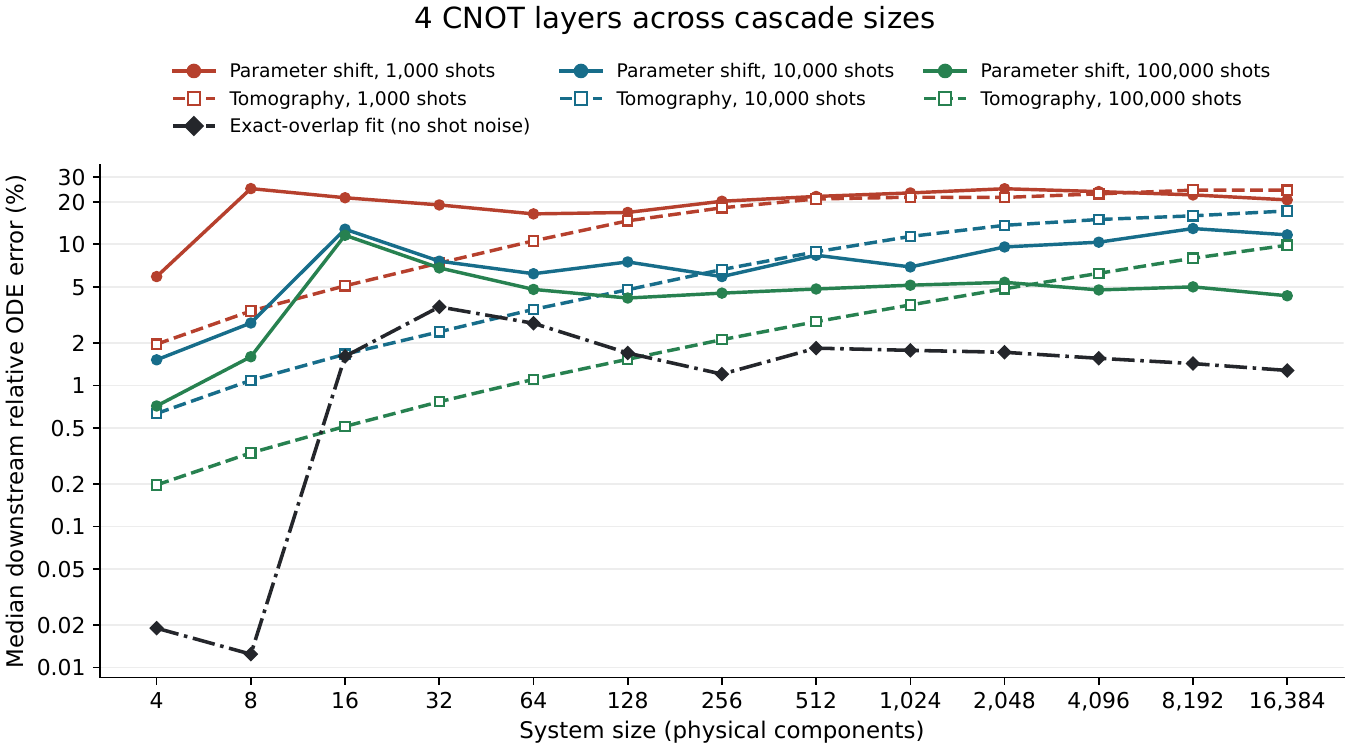}
 \caption{\textbf{Single-restart downstream error across cascade sizes.}
 Points show the median relative ODE error at the end of one
 follow-on segment. At each size, finite-shot medians pool the eligible checkpoint and
 repetition pairs from eight repetitions. Both methods use the same
 target states, exact target norms and sign convention. Colors denote accepted shots per
 checkpoint. Solid circles denote parameter-shift fitting and
 dashed squares denote positivity-aware tomography. The black
 dash-dot curve shows the four-layer fit using exact overlaps
 on the same checkpoints. Both axes are logarithmic.}
 \label{fig:accepted-shots}
\end{figure}

Figure~\ref{fig:accepted-shots} shows that the lower-error method
depends on both system size and shot budget. At \(10^5\) shots,
the fit has lower median downstream error at every tested size
from \(4{,}096\) through \(16{,}384\) components (at \(1{,}024\) and
\(2{,}048\) components, tomography is still ahead at this budget). At \(16{,}384\)
components and \(10^4\) shots, the median error is \(11.7\%\)
for fitting and \(17.2\%\) for tomography. For a \(15\%\)
median-error target at this size, the lowest tested budgets
that meet the target are \(10^4\) shots for fitting and \(10^5\)
for tomography. At smaller sizes or more stringent error targets,
the ordering can change. For example, at \(1{,}024\) components
and \(10^5\) shots, tomography gives \(3.72\%\) median error
and the fit gives \(5.13\%\).

The black curve shows that the error from a four-layer fit can vary
with dimension even with exact overlaps. It includes the error of
the fitted circuit, the Carleman evolution in the follow-on segment,
and any error already present in the shared checkpoint sequence.
The shot comparison applies to this cascade and these reconstruction
protocols. It counts accepted measurements for one reconstruction,
with exact target norms supplied to both methods. Total quantum
execution costs would also include rejected attempts, estimating
norm and phase, and preparing the reconstructed state for subsequent
evolution.

\FloatBarrier

\Needspace{6\baselineskip}
\section*{Discussion}

Keeping the evolution generator fixed lets segments of the same length reuse the same evolution circuit. Rebuilding the tensor hierarchy from the fitted checkpoint record also restores consistency among the retained blocks, so the local truncation bound applies to each sufficiently short segment. This design offers several practical advantages over existing extensions of quantum Carleman linearization. Unlike pivot-updating or chart-switching schemes \cite{endo2026divergence,novikau2025globalizing,wang2026pivot}, our protocol keeps both the Carleman embedding and the evolution generator unchanged across restarts. Compared with coherent algorithms whose truncation degree grows with the simulation horizon for norm-preserving dynamics \cite{brustle2025quantum}, and with fast-forwarding algorithms for weakly nonlinear dissipative dynamics \cite{li2026fastforwarding}, restarting at a fixed degree bounds the circuit width and applies to dissipative systems as well. Unlike variational ODE solvers that optimize directly against an ODE residual \cite{lubasch2020variational,kyriienko2021solving}, our hybrid scheme evolves each segment with a linear solver. That structure lets us tie local approximation tolerances to explicit checkpoint error bounds. The measurement and reload costs of rebuilding a state between segments, which any restart protocol must pay, are analyzed by Guo et al.\cite{guo2026measurement}.

At each checkpoint, variational restarting trades direct coordinate reconstruction for overlap measurements, classical optimization, and separate norm and phase readout. This trade is most useful when checkpoint states admit compact preparation circuits. In exact-overlap cascade tests, deeper circuits improve fitting accuracy at the cost of extra gates and trainable parameters. Warm-starting from previous checkpoint parameters also reduces optimization iterations substantially when consecutive states vary smoothly. In the single-restart size sweep with exact target norms, a fixed-depth ansatz can reach a given downstream accuracy with fewer accepted shots than positivity-aware tomography. This provides an alternative to tomography-based restarts \cite{endo2026divergence} when a compact circuit captures the target state well. At smaller sizes or tighter error targets, however, tomography can still achieve lower error. Basis measurements recover coordinates accurately in that regime and avoid the expressivity floor of a shallow ansatz; sample-optimal tomography schemes\cite{haah2017sample} would strengthen that baseline further. Overall, the better choice depends on circuit expressivity, fit quality, shot budget, target accuracy, and the trainability of the ansatz.\cite{cerezo2021variational,mcclean2018barren}

The two conditional error bounds reflect different modeling trade-offs rather than a universal ordering. Once a trajectory-tube growth bound and local allowances are established, Theorem~\ref{thm:conditional-global-error} requires only a scalar recurrence per segment. However, a conservative scalar growth bound loses directional information between variables and can stop certifying early when the tube radius is reached. Theorem~\ref{thm:component} resolves how errors propagate through the polynomial map across variables. It can remain tighter when directional coupling matters or when observed coordinatewise transfer errors are available a posteriori. Evaluating Theorem~\ref{thm:component} requires reference checkpoints and bounds on the map's Taylor coefficients, which is practical mainly for small or structured maps. Taking entrywise magnitudes or assigning uniform coordinate allowances can also make the bound loose in high dimensions.

Our benchmarks cover two distinct regimes. The two-component system verifies circuit operation with exact readout, while the cascade shows that a fitted record supports repeated restarts with exact overlaps. End-to-end finite-shot performance remains open. With independent samples of ideal circuit outcomes, verification measurements can certify an accepted record at a stated confidence level. Even so, fitting or verification can exhaust the shot budget before certification succeeds. A finite-shot closed-loop study would measure attempted shots, the fraction of runs completing within budget, and the endpoint error of completed runs.

Both benchmarks follow bounded trajectories: the two-component system contracts after a transient, and the cascade includes linear decay. Chaotic dynamics and trajectories near basin boundaries remain untested.\cite{lewis2024limitations} Where perturbations grow over time, a fixed endpoint tolerance can require smaller local errors as the simulation horizon increases. Near a basin boundary, maintaining accuracy also requires staying below the distance to that boundary. The strongest regime for variational restarts is therefore a stable or contractive trajectory whose checkpoint states can be prepared efficiently and reused. For such problems, a checkpoint certificate turns the initial convergence horizon into a step-size rule. It also gives hardware experiments a concrete benchmark, provided each restart meets its error allowance.

\section*{Methods}

\noindent
The following sections specify how to implement the restart, set the
error allowances, and reproduce the comparisons. M1 describes the
encoding, evolution and readout. M2 explains how the error budgets and
checkpoint bounds are used. M3 specifies the numerical protocols and
identifies the quantities evaluated exactly or sampled. Supplementary
Sections~\ref{sec:S1}--\ref{sec:S8} collect the derivations, circuit constructions, numerical
certificate details, and proofs behind these procedures.

\subsection*{M1. State preparation, circuit evolution and readout}
\label{sec:encoding-evolution}

For \(\dot\bu=A_1\bu+A_2(\bu\otimes\bu)\), truncate the linear tensor
hierarchy at degree \(N\) and write \(\mathcal A^{(N)}\) for its
generator. Its record-dependent input is
\(\mathcal C_N(\bv)=\bigoplus_{k=1}^N \bv^{\otimes k}\).
At step length \(h\), set \(\mu=\mu_2(A_1)\) and
\(\rho=\|\bv\|_2\|A_2\|_2\int_0^h e^{\mu s}ds\), where
\(\mu_2(M)=\lambda_{\max}[(M+M^\dagger)/2]\).
For \(\rho<1\), the first-block truncation error is at most
\(\|\bv\|_2e^{\mu h}\rho^N/(1-\rho)\) (Supplementary Section~\ref{sec:S1}).
The current horizon is the first \(h\) with \(\rho=1\), or infinity
if the threshold is never reached.

The normalized Carleman state uses unary labels for degree \(k\) and input
weight \(r_j^k e^{ik\alpha_j}/\sqrt{Z_j}\), with
\(Z_j=\sum_{k=1}^N r_j^{2k}\). Initialize the last label qubit to one. For each \(k=1,\ldots,N-1\),
a rotation on the next label qubit, controlled by the preceding one,
leaves the fraction \(\cos^2(\vartheta_{j,k}/2)\) of the remaining
squared amplitude on degree \(k\), where
\[
 \cos^2(\vartheta_{j,k}/2)=
 \frac{r_j^{2k}}{\sum_{\ell=k}^N r_j^{2\ell}}
 =\frac{1}{\sum_{m=0}^{N-k}r_j^{2m}} .
\]
This construction assumes \(r_j>0\). For the homogeneous ODE in
Eq.~\eqref{eq:quadratic-ode}, an exactly zero input stays zero.
For \(N=2\) the formula gives \(\vartheta_{j,1}=2\arctan r_j\).
Each occupied label contributes a phase \(e^{i\alpha_j}\) and
controls one ansatz call on its data register
(Fig.~\ref{fig:restart-circuits}a and Supplementary Fig.~\ref{fig:prep}).

For the evolution, shift the padded generator by
\(\omega=N\max(0,\mu+\|A_2\|_2)\) and write
\(\omega I-\At=L_{\rm op}+iH_{\rm op}\), where \(\At\) is the padded
Carleman generator, \(L_{\rm op},H_{\rm op}\) are Hermitian, and
\(L_{\rm op}\succeq0\).
The LCHS representation expresses the shifted propagator
\(e^{-h_j(L_{\rm op}+iH_{\rm op})}\) as a weighted integral of the unitaries
\(e^{-ih_j(\xi L_{\rm op}+H_{\rm op})}\).\cite{an2023linear,an2026quantum}
A quadrature rule replaces the integral with a weighted sum.
A preparation circuit loads the quadrature weights, a selection
circuit applies the corresponding node unitary, and weight
unpreparation gives the normalized sum in the all-zero ancilla
block. The known restoring factor \(s_j\) incorporates the
normalization of the weighted sum and the factor \(e^{h_j\omega}\).
The long-run gate-level benchmark synthesizes the node unitaries
directly. The two-node oracle-walk control uses Chebyshev
polynomials.\cite{gilyen2019quantum}

Let \(\bw_j\) be the projected first block of the evolved, normalized
state with the evolution ancillas in the all-zero state. Selecting this outcome
has probability \(p_j=\|\bw_j\|_2^2\), so multiplying the branch norm
\(\sqrt{p_j}\) by the restoring factor \(s_j\sqrt{Z_j}\) gives
\(s_j\sqrt{Z_jp_j}\). On the same branch, applying the inverse trial
circuit gives an all-zero data outcome with conditional probability
\(F_j(\bth)=|\langle\phi(\bth)|\bw_j\rangle|^2/p_j\) for \(p_j>0\). The output phase is the argument of the overlap between the
fitted state and the selected first block. Two settings of a
controlled interference measurement give its real and imaginary
parts, as described in Supplementary Section~\ref{sec:S3}.
The norm, fitted angles and phase define the next record.

\subsection*{M2. Local budgets and checkpoint error estimates}
\label{sec:local-budgets}

Theorem~\ref{thm:conditional-global-error} requires a bound on the
error introduced by one segment starting at its actual input
\(\bu_j\). Insert the exact truncated first block and the realized
first block between \(\Phi_{h_j}(\bu_j)\) and \(\bu_{j+1}\) in the
triangle inequality. This gives
\(\varepsilon_j=C_j+\mathcal E_j+D_j^{\rm tr}\), where \(C_j\)
bounds truncation, \(\mathcal E_j\) bounds circuit error in the
restored physical scale, and \(D_j^{\rm tr}\) bounds the distance
from the realized block to the next restart record. These
allowances are chosen over admissible inputs, for example
\(\|\bu_j-\bu(t_j)\|_2\le B_j\).

The transfer term connects a measurable overlap tolerance to
the state error needed by the theorem. With exact norm \(r\)
and aligned phase, a fidelity \(F\) gives a transfer distance
\(r\sqrt{2(1-\sqrt F)}\). This is the case used in
Eq.~\eqref{eq:cascade-local-budget}. Supplementary Section~\ref{sec:S4}
gives the more general conversion when the norm and phase are
estimated from measurements.

The scalar bound follows the separation of two exact ODE solutions
during a segment. One starts from the computed checkpoint and the other
continues the reference trajectory. The growth estimate applies while
both lie inside the reference tube. The step check keeps the comparison
flow in that tube, and the next local allowance accounts for the error
introduced by the implemented segment and restart.

The componentwise bound follows the effect of the incoming error
through the polynomial first-block map. It then adds the map's
one-step defect at the reference input and the discrepancy introduced by
transfer into the next restart state. For a numerically extracted map,
the discrepancy with the implemented map contributes to the transfer
allowance on the region where that discrepancy is bounded
(Supplementary Section~\ref{sec:S5}). Supplementary Section~\ref{sec:S8} gives both proofs
and the conditional failure-probability argument.

\subsection*{M3. Numerical protocols}
\label{sec:numerical-protocols}

The two-component runs use the analytic solution as reference and
the unnormalized state for the horizon check. The long gate-level
run uses \(N=2\), \(h=0.0625\), a 128-node Gauss--Legendre rule with
cutoff 128, statevector-derived angles and exact readout probabilities.
The componentwise certificate uses six physical input columns
extracted from the vacuum block, a \(2\times10^{-10}\) spectral map
margin and upward-rounded recurrence coefficients. The circuit block
and analytic reference are evaluated in floating point. See
Supplementary Sections~\ref{sec:S2} and \ref{sec:S5} and Table~\ref{tab:certificate-inputs} for the budget details.

The cascade embeds the affine source in a constant component and
uses a sparse order-five recurrence with steps at 75\% of the current
Carleman horizon, shortening the final step to reach \(T=20\).
The eighth-order Dormand--Prince method (DOP853) integrates the recurrence and the separate ODE reference.\cite{hairer1993solving}
To assess proximity to steady state, we integrate the direct ODE to
\(T=240\) with relative and absolute tolerances \(2\times10^{-12}\)
and \(2\times10^{-14}\), respectively. The resulting state's ODE
residual has Euclidean norm \(1.2\times10^{-14}\).
The ansatz alternates \(R_y\) rotations and even- and odd-bond CNOT
layers. In the 1,024-component closed-loop experiment, exact-gradient
limited-memory Broyden--Fletcher--Goldfarb--Shanno optimization with
bounds (L-BFGS-B)\cite{byrd1995limited} stops at \(10^{-5}\) infidelity or 2,000
iterations, and the restart restores the exact norm and sign.
For Fig.~\ref{fig:accepted-shots}, we fix the circuit at four CNOT
layers and generate a full-vector restart checkpoint sequence at each
size using the same step rule. The exact-overlap comparison uses
L-BFGS-B with a cap of 200 iterations per fit. The finite-shot
comparison uses warm-started, layerwise parameter-shift gradient
descent with binomial overlap counts and tomography with multinomial
basis counts and a warm prior. We score each eligible checkpoint
and use eight repetitions per finite-shot budget. Supplementary
Section~\ref{sec:S7} gives the implementation details.

\paragraph{AI assistance.}
OpenAI Codex was used to assist with developing the simulation code and with formal proof verification in Lean (\url{https://github.com/barseniev/variational_carleman_restarts/tree/main/formal-verification}). All code, proofs, and results were reviewed and verified by the authors.

\paragraph*{Data availability}
No external datasets were analyzed in this study. All numerical data supporting the findings and figures are generated directly by the code and Jupyter notebooks publicly available at \url{https://github.com/barseniev/variational_carleman_restarts} and are reported within the manuscript and its Supplementary Information.

\paragraph*{Code availability}
All code required to reproduce the numerical experiments and figures is publicly available at \url{https://github.com/barseniev/variational_carleman_restarts}.

\paragraph*{Acknowledgments}
This work was supported by the Russian Science Foundation (RSF), grant No.~25-21-00882, \url{https://rscf.ru/en/project/25-21-00882/}. B.A., Z.S., and I.Z.\ acknowledge affiliation with the Skolkovo Institute of Science and Technology (Skoltech). Q.V.\ acknowledges support from the HSE Basic Research Program (project HSE-BR-2025-021).

\paragraph*{Author contributions}
B.A.\ conceived the study, developed the theory and performed the
numerical experiments. Z.S.\ developed the variational fitting
component. Q.V.\ contributed to the selection and formulation of the
benchmark examples and provided expertise in ordinary differential
equations. I.Z.\ supervised the research.

\paragraph*{Competing interests}
The authors declare no competing interests.

\bibliographystyle{unsrtnat}
\bibliography{references-revised}

\clearpage

\ifSubfilesClassLoaded{\newcommand{\mainref}[1]{\ref{Main-#1}}\maketitle
}{\newcommand{\mainref}[1]{\ref{#1}}\section*{Supplementary Information}}

\newcommand{\norm}[1]{\lVert#1\rVert}
\setcounter{section}{0}
\setcounter{figure}{0}
\setcounter{table}{0}
\setcounter{equation}{0}
\renewcommand{\thesection}{S\arabic{section}}
\renewcommand{\thefigure}{S\arabic{figure}}
\renewcommand{\thetable}{S\arabic{table}}
\renewcommand{\theequation}{S\arabic{equation}}
\renewcommand{\theHsection}{supplement.\arabic{section}}
\renewcommand{\theHfigure}{supplement.\arabic{figure}}
\renewcommand{\theHtable}{supplement.\arabic{table}}
\renewcommand{\theHequation}{supplement.\arabic{equation}}

\section{Euclidean Carleman truncation}\label{sec:S1}
Consider \(\dot u=A_1u+A_2(u\otimes u)\) with \(u(0)=v\in\mathbb C^d\).
Here \(A_1\) and \(A_2\) act on \(\mathbb C^d\) and
\(\mathbb C^{d^2}\), respectively, with values in \(\mathbb C^d\).
Use Euclidean vector norms, the associated Hilbert tensor-product
norms and the induced spectral operator norms. Set \(r=\norm{v}\),
\(\beta=\norm{A_2}\), and
\(\mu=\mu_2(A_1)=\lambda_{\max}((A_1+A_1^\dagger)/2)\), where
\(\lambda_{\max}\) denotes the largest eigenvalue. Define
\(\rho(t)=r\beta\int_0^t e^{\mu s}\,ds\). For a homogeneous
linear solution \(y\), the numerical-abscissa bound gives
\((d/dt)\norm{y}^2=2\operatorname{Re}\langle y,A_1y\rangle
\le 2\mu\norm{y}^2\), hence \(\norm{e^{tA_1}}\le e^{\mu t}\)
for \(t\ge0\). Define the homogeneous Duhamel coefficients by
\[
 u_1(t)=e^{tA_1}v,\qquad
 u_k(t)=\int_0^t e^{(t-s)A_1}
     \sum_{p=1}^{k-1}A_2\bigl(u_p(s)\otimes u_{k-p}(s)\bigr)\,ds .
\]
Since \(\norm{e^{tA_1}}\le e^{\mu t}\), induction gives
\[
 \norm{u_k(t)}
 \le r e^{\mu t}(k-1)\int_0^t \rho'(s)\rho(s)^{k-2}\,ds
 =r e^{\mu t}\rho(t)^{k-1}\qquad (k\ge2).
\]
The term \(u_1\) satisfies the bound at \(k=1\). For
\(k\ge2\), each product in the sum is bounded by
\(r^2e^{2\mu s}\rho(s)^{k-2}\) by the induction hypothesis and
\(\norm{x\otimes y}=\norm x\norm y\). Multiplying by
\(\beta e^{\mu(t-s)}\) gives the displayed integrand.
The integral is the increment of \(\rho^{k-1}/(k-1)\).
If \(r\beta=0\), every coefficient above degree one vanishes.

Fix \(h\) with \(\rho(h)<1\). There is an \(R>1\) with
\(R\rho(h)<1\). The power series
\(U(z,t)=\sum_{k\ge1}z^k u_k(t)\) and the Cauchy products of its
tensor powers converge absolutely and uniformly for
\(|z|\le R\), \(0\le t\le h\). The coefficient recurrence allows
term-by-term integration in the Duhamel equation, so \(U\) is the
unique ODE solution from \(zv\) on this interval. In particular,
\(U(1,t)=u(t)\).

For each block \(m\), the exact tensor \(U(z,t)^{\otimes m}\)
satisfies the Carleman block equation by the product rule and has
no powers below \(z^m\). Taking coefficients through degree \(N\)
in the integral form of these block equations commutes with the
time integrals by uniform convergence on a circle \(|z|<R\).
The coefficient of each \(z^k\), \(k\le N\), in the first
\(N\) blocks therefore solves the finite linear system, since its
input from block \(N+1\) vanishes. At time zero this coefficient
equals \(v^{\otimes k}\) in block \(k\) and zero in the other
blocks. Summing the coefficient solutions and using uniqueness of
the finite linear system identifies its first block with
\(\sum_{k=1}^N u_k(t)\). Writing \(\widehat u(t)\) for this truncated first block and summing
the omitted norm bounds gives
\[
 \norm{u(t)-\widehat u(t)}
 \le r e^{\mu t}\frac{\rho(t)^N}{1-\rho(t)} .
\]

\section{Uniform local allowances in the figures}\label{sec:S2}
\paragraph{Projected order-five control.}
For segment \(j\) between checkpoints \(t_j\) and \(t_{j+1}\), let
\(\mathcal D_j\) be the difference between the rescaled projected first-block
map and the exact first-block exponential, with the same truncated hierarchy and
elapsed time. On the incoming norm ball \(\{\norm{v}\le R\}\), where \(R\) bounds
the incoming norm, the local implementation
allowance is \(\norm{\mathcal D_j}(\sum_{k=1}^N R^{2k})^{1/2}\). The factor
is the norm bound for the unnormalized direct sum of tensor powers.
Section~\ref{sec:S1} gives the same-input truncation allowance.
The scalar checkpoint recurrence in Theorem~\mainref{thm:conditional-global-error}
combines the local allowances with bounds on perturbation growth.

\paragraph{Refined two-component circuit.}
Use the article's benchmark
\(\dot a=a-a^2\), \(\dot b=-b+ab/4\), with
\((a(0),b(0))=(3e^{i\pi/4}/4,1/4)\). Write \(h=t_{j+1}-t_j\),
\(q=e^h-1\), and \((a,b)\) for an incoming state. Let \(\sigma\)
be the radius of the incoming ball centered at the exact checkpoint,
and let \(a_{\min}\) be a nonnegative lower bound on \(\operatorname{Re}a\)
on that ball. Write \(C_j\) for the segment's Euclidean truncation allowance.
The exact flow and the first block of the order-two truncation are
\[
 \left(\frac{e^h a}{1+qa}, e^{-h} b(1+qa)^{1/4}\right),
 \qquad
 \left(e^h a(1-qa), e^{-h} b(1+qa/4)\right).
\]
For \(\operatorname{Re}a\ge a_{\min}\ge0\), the magnitude of the
difference of the first components
is at most \(e^h q^2 |a|^3/(1+qa_{\min})\). For the second,
use the analytic branch of \(f(z)=(1+z)^{1/4}\) on
\(\operatorname{Re}(1+z)>0\) with \(f(0)=1\).
The remainder along the line from \(0\) to \(qa\) is
\((qa)^2\int_0^1(1-s)f''(sqa)\,ds\).
Here \(f''(z)=-(3/16)(1+z)^{-7/4}\) and
\(|1+sqa|\ge1\). Integrating \(1-s\) gives the bound
\((3/32)e^{-h}|b|q^2|a|^2\) on the second difference. Taking the coordinate
maxima on the incoming ball and combining in quadrature gives \(C_j\).

For center \(u=u(t_j)\) and \(\norm{v-u}\le\sigma\),
\[
 \norm{v\otimes v-u\otimes u}
 \le \norm{v-u}(\norm v+\norm u)
 \le \sigma(2\norm u+\sigma).
\]
Apply this inequality to the quadratic columns of the measured circuit
discrepancy and apply \(\norm{v-u}\le\sigma\) to its linear columns.
Adding the discrepancy evaluated at \(u\) gives the circuit allowance
in the main text. The discrepancy keeps the padded output rows.

For the logarithmic norm, let \(c=1/a(0)-1\), \(\chi_j=e^{-t_j}\),
and \(\chi_{j+1}=e^{-t_{j+1}}\). Here \(\operatorname{Re}c<0\).
On the reference segment, the real part of \(1+c e^{-t}\) lies
between \(m=1+\operatorname{Re}c\,\chi_j>0\) and
\(M=1+\operatorname{Re}c\,\chi_{j+1}\), giving
\[
 \operatorname{Re}a(t)\ge
 \frac{m}{M^2+(\operatorname{Im}c\,\chi_j)^2},\qquad |a(t)|\le 1/m .
\]
Since \(1/m<4\) on this example, \(|b(t)|\le |b(0)|\) along the
reference. Enlarge the coordinate bounds by \(\sigma\) for the tube.
If \(d_1,d_2\) bound the Hermitian Jacobian diagonal entries from
above and \(g\) bounds the off-diagonal magnitude, the Rayleigh
quotient is bounded above by the larger eigenvalue of
\(\left(\begin{smallmatrix}d_1&g\\g&d_2\end{smallmatrix}\right)\).
Applying this to \(d_1=1-2\operatorname{Re}a\) and
\(d_2=-1+\operatorname{Re}a/4\) with the tube extremes yields the
piecewise constant propagation factors for the scalar bound in Fig.~\mainref{fig:circuit-restart}a of the main text.

\paragraph{Circuit implementations and numerical diagnostics.}
In the two-node oracle-walk control, \(N=2\), \(h=0.125\), and the
per-node Chebyshev tail tolerance is \(10^{-4}\). Statevector verification
of the explicit 16-qubit circuit against its same-settings projected
linear combination of Hamiltonian simulations (LCHS) block gives a one-segment discrepancy of \(1.1\times10^{-16}\).
That coarse quadrature induces attenuation under repeated restarts.
The long-run circuit instead synthesizes the four-qubit Hermitian
node unitaries and coherently selects among them. It uses a seven-qubit
quadrature index and one selection flag. Evolution uses 12 qubits
and 2,178 Qiskit instructions before elementary-gate decomposition.
The Hadamard circuit adds one control qubit. The 128-node rule uses
eight Gauss--Legendre points per panel, with unit-width panels on
\([-4,4]\), outer panel width at most 32, and cutoff 128. On the six
physical input columns, the rescaled projected block differs from the
independently evaluated LCHS sum by \(8.9\times10^{-16}\) in spectral
norm and from the exact order-two exponential by \(6.15\times10^{-6}\).
The largest observed noiseless transfer error through 192 segments is
\(6.8\times10^{-16}\). These discrepancies are computed in
floating point. A rigorous numerical certificate additionally
requires validated enclosures for the map and reference margins
used below.

For Supplementary Fig.~\ref{fig:S1}, the order-five projected LCHS calculation
uses \(h=0.125\), cutoff 192, eight Gauss--Legendre points per panel,
outer widths at most four, unit-width panels on \([-4,4]\), and a
per-node Chebyshev tail tolerance of \(10^{-9}\). Both trajectories
use the same map. One carries the full hierarchy forward and the other rebuilds
the tensor powers from the restored first block. The first step is shared.

For the long gate-level run in Fig.~\mainref{fig:circuit-restart}a, Theorem~\mainref{thm:conditional-global-error} uses a
radius-\(0.12\) tube, the two-component truncation allowances above,
and circuit and transfer allowances. The envelope first exceeds
the tube radius at \(t=2.125\), so the last checkpoint certified under the stated numerical allowances
is \(t=2.0625\).

\paragraph{Uniform success probability and horizon checks for the long run.}
For each analytic incoming center \(u(t_j)\), let
\(R_j=\|u(t_j)\|+\sigma\) and split the extracted rescaled padded
first-block map \(M=(M_{\rm lin},M_{\rm quad})\).
The numerator in the selected-block amplitude is lower-bounded on the
incoming ball by
\[
 m_j=\Big[\|M\mathcal C_2(u(t_j))\|-
 \sigma(\|M_{\rm lin}\|+\|M_{\rm quad}\|(2\|u(t_j)\|+\sigma))\Big]_+ .
\]
Here \(\mathcal C_2(v)=v\oplus(v\otimes v)\), and \([x]_+=\max(x,0)\).
A spectral map margin is subtracted from the center term and added to
the norms of the two blocks. For the circuit restoring scale \(s_j\),
the denominator is at most
\(s_j(R_j^2+R_j^4)^{1/2}\). Squaring the ratio gives the plotted
probability lower bound. On the radius-\(0.12\) tube, the maximum
Carleman horizon ratio is \(0.07239\) through \(T=12\).
The per-interval logarithmic-norm upper bounds are negative
from \(t=0.1875\), and the same analytic argument with
\(0\le e^{-t}\le e^{-0.3125}\) bounds all later times by
\(\ell(t)\le -0.05523\).

\begin{figure}[!htbp]
 \centering
 \includegraphics[width=0.83\linewidth]{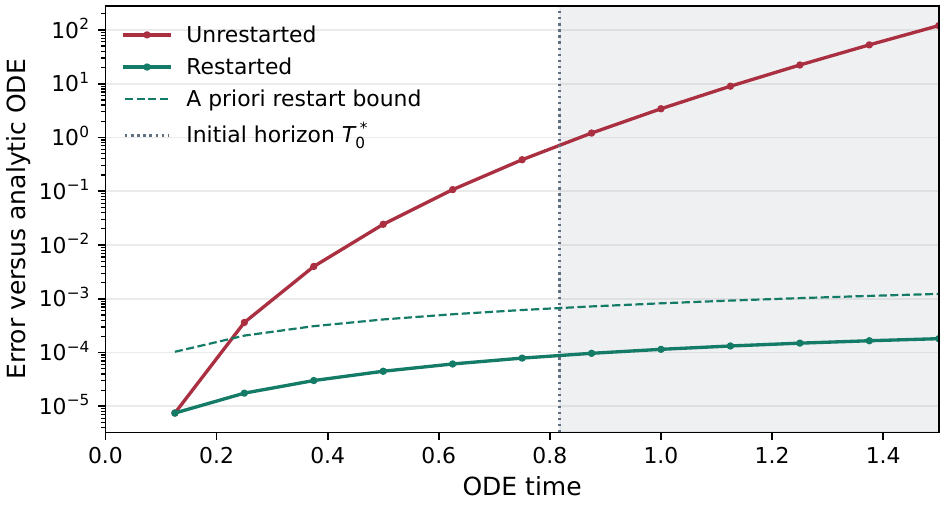}
 \caption{Order-five projected LCHS with rebuilt and carried-forward tensor powers.
 The shaded interval starts at the initial Euclidean Carleman horizon,
 marked \(T_0^*\) in the plot and denoted by \(H(\bu(0))\) in the
 article. The dashed curve shows the a priori error bound for the
 restarted trajectory.}
 \label{fig:S1}
\end{figure}
\begin{figure}[!htbp]
 \centering
 \panelhead
 \includegraphics[width=\linewidth]{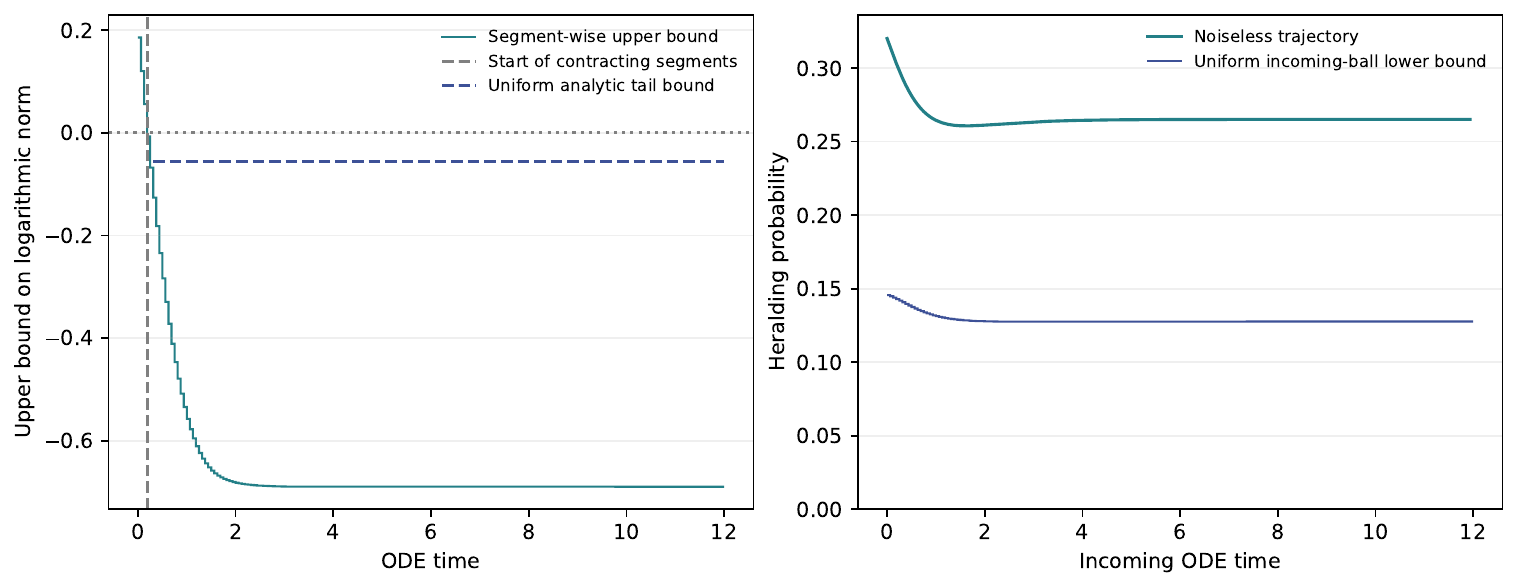}
 \caption{\textbf{a}, Logarithmic-norm bounds over the reference tube.
 \textbf{b}, Uniform lower bounds on the probability of selecting the first block and observed probabilities
 from the same noiseless circuit.}
 \label{fig:S2}
\end{figure}
\FloatBarrier

\section{Circuits for state preparation and readout}\label{sec:S3}
At checkpoint \(j\), let the record \((r_j,\alpha_j,\bth_j)\) specify
the norm, phase and preparation angles, with \(r_j>0\). Let
\(\ket{\phi(\bth)}=U(\bth)\ket{0^n}\) be the prepared state on
\(n=\lceil\log_2 d\rceil\) data qubits. On the label qubits
\(q_1,\ldots,q_N\), \(\ket{D_k}\) has ones in the last \(k\)
positions and zeros elsewhere. The normalized Carleman state is
\begin{equation}
 \ket{\Psi_j}=\frac{1}{\sqrt{Z_j}}\sum_{k=1}^N
 r_j^k e^{ik\alpha_j}\ket{D_k}\otimes\ket{0}^{\otimes(N-k)}
 \otimes\ket{\phi(\bth_j)}^{\otimes k},\qquad
 Z_j=\sum_{k=1}^N r_j^{2k}.
 \label{eq:supp-state}
\end{equation}
Here each data zero denotes a full data register.
Set the last unary label to one. The \(y\)-axis rotation extending degree
\(k\) to \(k+1\) uses
\(\cos^2(\vartheta_{j,k}/2)=r_j^{2k}/\sum_{l=k}^N r_j^{2l}\).
For \(r_j>0\), the squared weight reaching rotation \(k\)
is \(\sum_{l=k}^N r_j^{2l}/Z_j\) by induction. Multiplying by
\(\cos^2(\vartheta_{j,k}/2)\) leaves \(r_j^{2k}/Z_j\) on label
\(D_k\), while the sine branch carries the remaining weight to the
next rotation. The last label retains the final weight. Applying
the gate \(P(\alpha_j)=\operatorname{diag}(1,e^{i\alpha_j})\) to each
label qubit gives \(e^{ik\alpha_j}\) on
\(D_k\), and controlled preparation loads its \(k\) occupied data
registers. This proves Eq.~\eqref{eq:supp-state}. At \(r_j=0\)
there is no normalized lifted state. For the homogeneous ODE,
an exactly zero record can be propagated as zero without preparing it.

For step length \(h=t_{j+1}-t_j\), write
\(\omega I-\widetilde{\mathcal A}=L_{\rm op}+iH_{\rm op}\),
where \(\widetilde{\mathcal A}\) is the padded generator and
\(\omega\) is the real shift that makes \(L_{\rm op}\) positive
semidefinite. Let \(\xi_\ell\) and \(w_\ell\) be the quadrature
nodes and weights. The node unitary is
\(e^{-ih(\xi_\ell L_{\rm op}+H_{\rm op})}\).
For the direct node circuit, prepare the index amplitudes
\(\sqrt{|w_\ell|/\gamma}\) with \(\gamma=\sum_\ell|w_\ell|\).
Apply the selected node unitary and the phase of its weight, then
unprepare the index. The resulting vacuum block has restoring scale
\(s_j=\gamma e^{\omega h}\). In the oracle-walk variant, the
index weights also include the expansion coefficients.

Let \(U_{\Psi_j}\) prepare \(\ket{\Psi_j}\) and \(V_h\) denote the
evolution circuit. Write \(p_j\) for the first-block selection
probability and \(F_j\) for the fitted fidelity conditional on that
selection, when \(p_j>0\). For phase estimation, apply a Hadamard test to
\(W=(X_{q_N}\otimes U^\dagger(\bth_{j+1}))V_h U_{\Psi_j}\).
The \(X\) maps the degree-one label to zero. The overlap
\(z_j=\langle0|W|0\rangle\) satisfies \(|z_j|^2=p_j F_j\).
With the control phase set to \(0\) or \(-\pi/2\), the mean
control outcomes give the real or imaginary part of \(z_j\),
respectively. For \(z_j\ne0\), its argument gives the phase relative to
the fitted state.
\begin{figure}[!htbp]
  \centering
  \begin{quantikz}[row sep=0.25cm, column sep=0.25cm]
    \lstick{$q_1:\ket{0}$} & \qw & \qw & \gate{R_y(\vartheta_{j,2})} & \gate{P(\alpha_j)} & \ctrl{3} & \qw & \qw & \qw \\
    \lstick{$q_2:\ket{0}$} & \qw & \gate{R_y(\vartheta_{j,1})} & \ctrl{-1} & \gate{P(\alpha_j)} & \qw & \ctrl{3} & \qw & \qw \\
    \lstick{$q_3:\ket{0}$} & \gate{X} & \qw & \qw & \gate{P(\alpha_j)} & \qw & \qw & \ctrl{3} & \qw \\
    \lstick{Data \(1\): \(\ket{\mathbf 0}\)} & \qwbundle{n} & \qw & \qw & \qw & \gate{U(\bth_j)} & \qw & \qw & \qw \\
    \lstick{Data \(2\): \(\ket{\mathbf 0}\)} & \qwbundle{n} & \qw & \qw & \qw & \qw & \gate{U(\bth_j)} & \qw & \qw \\
    \lstick{Data \(3\): \(\ket{\mathbf 0}\)} & \qwbundle{n} & \qw & \qw & \qw & \qw & \qw & \gate{U(\bth_j)} & \qw
  \end{quantikz}
  \caption{\textbf{Preparation of the Carleman state from a restart record.}
  At truncation order \(N=3\), the \(X\) gate and rotation cascade
  prepare the weights of the unary labels \(001\), \(011\) and \(111\).
  The first rotation is unconditional because \(X\) sets \(q_3=1\).
  The phase gates attach \(e^{ik\alpha_j}\) to the label \(D_k\), and
  the controlled ansatz gates write \(k\) copies of \(\ket{\phi(\bth_j)}\)
  into the occupied data registers. The output is \(\ket{\Psi_j}\)
  given by Eq.~\eqref{eq:supp-state}.}
  \label{fig:prep}
\end{figure}
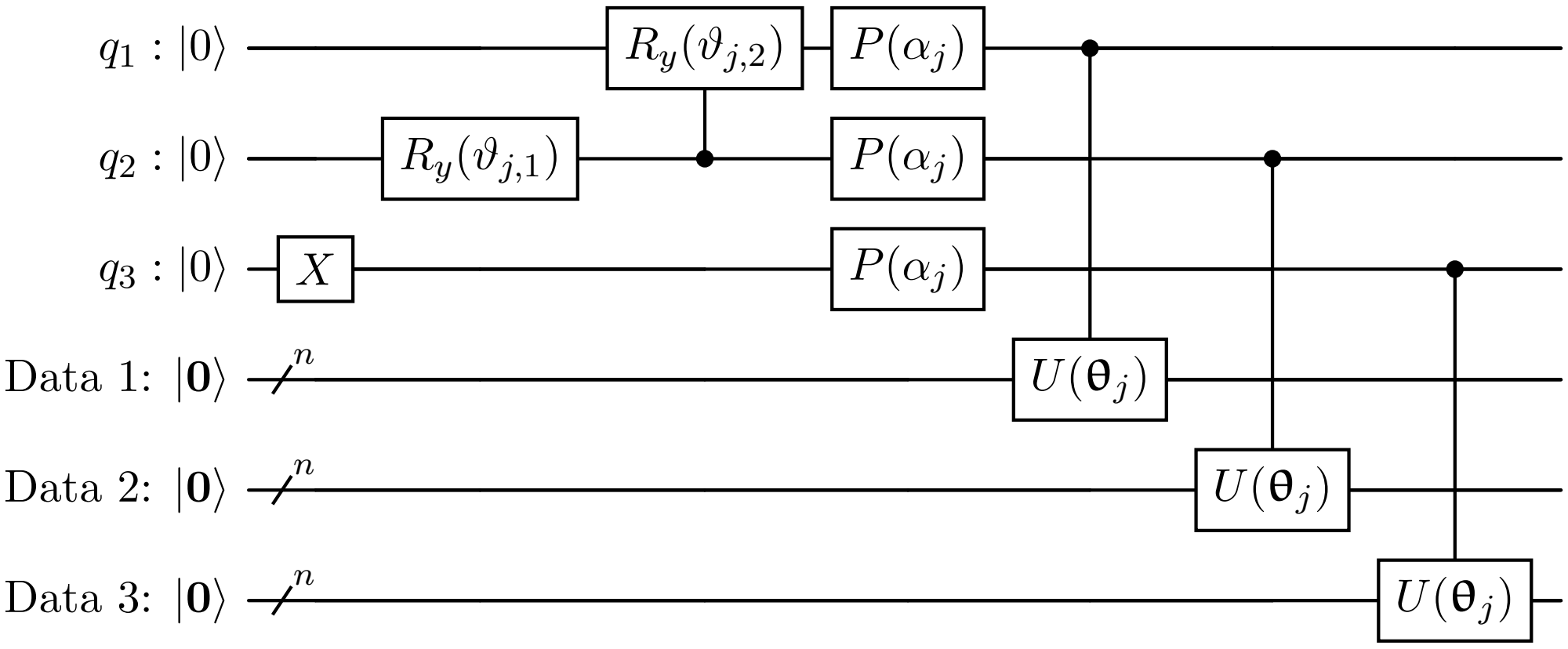

\FloatBarrier
\section{Local error and probability estimates}\label{sec:S4}
Let \(r\) be the realized endpoint norm and \(F\) the squared overlap
of its normalized direction with the fitted state. Aligned unit vectors
with overlap magnitude \(\sqrt F\) differ by
\(\sqrt{2(1-\sqrt F)}\). Multiplying by \(r\) gives the norm
of the state error at equal scale. Separately changing the scale
contributes at most the absolute norm error \(\delta_r\), and changing
the phase contributes at most \(r\delta_\alpha\), where
\(\delta_\alpha\) bounds the angular error in radians. In the main theorem the fit and readout errors
are relative to the realized block, including its padding.
The block discrepancy is taken before the transfer, and comparison
with the exact ODE flow supplies the truncation term. With fit
infidelity at most \(\tau_j\), realized block norm at most \(\bar r_j\),
absolute norm error \(\delta_{r,j}\), and angular phase error
\(\delta_{\alpha,j}\), let \(C_j\) and \(\mathcal E_j\) be the truncation and circuit
allowances. The local allowance for
Theorem~\mainref{thm:conditional-global-error} is
\[
 \varepsilon_j=C_j+\mathcal E_j+\delta_{r,j}
       +\bar r_j\bigl[\sqrt{2(1-\sqrt{1-\tau_j})}+\delta_{\alpha,j}\bigr].
\]
The three transfer terms allow the fitted direction, estimated
norm, and estimated phase to be checked separately.
Write \(w\) for the projected first block before scale restoration.
The probabilities of the selected branch and the overlap test are
\(p=\norm w^2\) and \(pF=|\langle\phi|w\rangle|^2\).
The inverse ansatz acts only on data so it preserves the total
success probability. For \(m\) retained outcomes and a fixed trial
angle, Hoeffding's inequality bounds the probability of an additive
fidelity error greater than \(\delta_F\) by
\(2e^{-2m\delta_F^2}\). Collecting \(m\) successes costs \(m/p\)
attempts in expectation. With a fixed attempt budget, a binomial
lower-tail bound gives the corresponding high-probability overhead,
provided a positive lower bound on \(p\) is available.

If a fixed batch bounds \(p\) between \(p_-\) and \(p_+\), the
monotone map \(p\mapsto s_j\sqrt{Z_jp}\) carries this interval to
an interval for the norm. For the phase, if the two Hadamard
sample means bound \(z\) to a disk of radius \(d<|\widehat z|\)
about their complex estimate \(\widehat z\), the angular error
is at most \(\arcsin(d/|\widehat z|)\). This follows by drawing
a tangent from the origin to the disk. Since \(|z|^2=pF\), small
\(pF\) increases the precision required of the two means.
Conditionally on the previous history, the per-query sampling
bounds apply with fresh samples at the chosen angles. Summing
the per-query failure allowances controls simultaneous precision
over a capped sequence. Bounds of this type control estimation
error. The optimizer's attainment of the target within the cap
requires the optimizer guarantee in Section~\ref{sec:S6}.

\paragraph{Independent verification of an estimated record.}
Consider independent ideal circuit samples after an optimizer has
returned its trial parameters. Use one fixed verification batch for
the success probability \(p\) and the conditional fidelity \(F\).
The success count has a binomial distribution, and conditional on
that count the successful overlap outcomes have a binomial
distribution. These distributions give a confidence interval
\([p_-,p_+]\) and a lower confidence bound \(F_-\).
Use fresh interference batches for a confidence disk of radius
\(d\) about the complex overlap estimate \(\widehat z\).
If \(d<|\widehat z|\), the angular error is bounded by
\(\arcsin(d/|\widehat z|)\). The restored-norm interval is
\([s\sqrt{Zp_-},\,s\sqrt{Zp_+}]\). Its upper endpoint may be used
for \(\bar r_j\), and the largest deviation from the returned
estimate bounds \(\delta_{r,j}\). With infidelity at most \(1-F_-\),
these quantities give a transfer allowance by the local error
formula in Methods.

The verification rule accepts a record only when the resulting
transfer allowance meets its prescribed budget. At a preassigned
failure allowance \(\eta_j\), the probability of accepting a
record whose transfer error exceeds that budget is at most
\(\eta_j\), conditional on the history before verification.
If any checkpoint cannot certify its record within the cap,
the protocol can stop. With deterministic truncation and circuit
allowances and the stability conditions in the main text, the
probability of \emph{returning a trajectory that violates the
certified bound} is at most \(\sum_j\eta_j\).
This controls erroneous certification. The probability of
returning a trajectory also depends on the optimizer and the
sample caps. These estimates describe finite sampling of ideal
circuits. Device errors require additional allowances.

\section{Componentwise endpoint certificate}\label{sec:S5}
Let \(\widehat F(x)=Dx+Q(x\otimes x)\) be the extracted physical
map, with linear coefficient \(D\) and quadratic coefficient \(Q\).
Let \(F\) be the implemented physical map and \(\eta\) a
spectral map margin. Assume the extraction error satisfies
\[
 \|F(v)-\widehat F(v)\|\le \eta\sqrt{\|v\|^2+\|v\|^4}.
\]
Write \(u_j=u(t_j)\) for the analytic reference in this section and
\(v_j\) for the numerical incoming state. For tube radius \(\sigma\),
set \(R_j=\|u_j\|+\sigma\). For \(e_j=v_j-u_j\) with
\(\|e_j\|\le\sigma\), expand
\[
 \widehat F(v_j)-u_{j+1}
  =\widehat F(u_j)-u_{j+1}+\widehat J_j e_j+Q(e_j\otimes e_j),
 \quad \widehat J_j w=Dw+Q(u_j\otimes w+w\otimes u_j).
\]
Each physical coordinate of \(F(v_j)-\widehat F(v_j)\) is
bounded by \(\eta(R_j^2+R_j^4)^{1/2}\). The Euclidean
transfer allowance \(D_j^{\rm tr}\) bounds each physical coordinate of the next
record's error relative to \(F(v_j)\), since discarding the padding
is nonexpansive. With \(\mathbf1\) denoting the vector of ones, an input bound \(|e_j|\le \mathbf X_j\) implies
\[
 |e_{j+1}|\le
 |\widehat F(u_j)-u_{j+1}|+
 \eta\sqrt{R_j^2+R_j^4}\,\mathbf1+
 |\widehat J_j|\mathbf X_j+|Q|(\mathbf X_j\otimes \mathbf X_j)+D_j^{\rm tr}\mathbf1.
\]
Substitute the right-hand side for \(\mathbf X_{j+1}\) and start from
\(\mathbf X_0=\mathbf 0\). Induction proves the claim on all steps where
\(\|\mathbf X_j\|_2\le\sigma\). In the notebook, the map discrepancy
margin is \(2\times10^{-10}\) and an additional \(5\times10^{-10}\)
is added per coordinate to the reference defect. The extracted map
and reference are evaluated in floating point. Defect, Jacobian
and quadratic coefficients are rounded up to a \(10^{-10}\)
grid before the recurrence. The nonnegative recurrence and
the checks \(\|\mathbf X_j\|_2^2<0.10^2\) and
\(\|\mathbf X_j\|_2^2<0.12^2\) use integers.
This rounding controls the recurrence once the starting upper
coefficients are supplied. It does not validate the floating-point
estimates from which those coefficients are obtained. The numerical
envelope is conditional on the stated map and reference margins.
The Lean project checks the monotone componentwise induction.
\section{Resource accounting and shot caps}\label{sec:S6}
A selection register indexes the linear and quadratic contributions
to the Carleman generator. Route the active registers to a common
one- or two-register port, apply the corresponding coefficient
oracle with a type flag, and reverse the routing. With unary labels,
the routing and label tests can be staged over the \(N\) positions.
Each routed swap uses \(O(n)\) elementary swaps on data, with
\(O(\log(2N))\) workspace gates per index comparison. The total
non-oracle cost is \(O(N(n+\log(2N)))\) per generator query.
Let \(\lambda_1,\lambda_2\) be the coefficient block-encoding
normalizations for \(A_1,A_2\), respectively. Use superscripts \([i]\) and \([p,p+1]\) to identify the
data registers on which a map acts. The \(N(N+1)/2\)
individual \(A_1\) terms in the diagonal blocks regroup by the occupied data register: with
unary labels, register \(i\) is occupied in block \(k\) exactly when
label qubit \(q_i=1\), so the diagonal part of the generator equals
\(\sum_i\Pi_i\otimes A_1^{[i]}\) with \(\Pi_i\) the projector onto
labels with \(q_i=1\), a sum of \(N\) terms of norm at most
\(\lambda_1\). The \(N(N-1)/2\) individual \(A_2\) terms in the off-diagonal blocks regroup
similarly. Let \(S_{\rm lab}\) update the
unary label to the output degree and \(C_p\) route the output
registers back to their designated positions. The regrouping gives \(N-1\) terms
\(T_p=S_{\rm lab}\,C_p\,(\Pi_p\otimes(\ket{\mathbf 0}\otimes A_2)^{[p,p+1]})\)
of norm at most \(\lambda_2\), with query-free label and register shifts. Preparing and unpreparing the
coefficient-weighted term index therefore produces a normalization at
most \(N\lambda_1+(N-1)\lambda_2\), and all \(N\) diagonal terms
share one controlled \(U_{A_1}\) call while all \(N-1\) off-diagonal
terms share one controlled \(U_{A_2}\) call, the routing swaps being
counted in the \(O(N(n+\log(2N)))\) query-free gates above
(cf.\ Lemma~5 and App.~G of Costa et al., \textit{npj Quantum Inf.}
\textbf{11}, 141 (2025)).

For the shift, on the block vector \(x=(x_k)_{k=1}^N\) the diagonal part
contributes at most \(\sum_k k\mu\norm{x_k}^2\) to the real quadratic
form. The off-diagonal blocks contribute at most
\(\sum_{k<N} k\beta\norm{x_k}\norm{x_{k+1}}\).
Using \(2ab\le a^2+b^2\), the combined contribution is at most
\(\sum_k k(\mu+\beta)\norm{x_k}^2\). Thus on the physical padded
subspace the shift by \(N\max(0,\mu+\beta)\) suffices. Padding
outside the physical subspace is taken as decoupled and zero.
The shifted normalization is \(O(N\Lambda)\), where
\(\Lambda=\lambda_1+\lambda_2+\max(0,\mu+\beta)\).

For \(B=\omega I-\widetilde{\mathcal A}=L_{\rm op}+iH_{\rm op}\), the node Hamiltonian is
\[
 \xi L_{\rm op}+H_{\rm op}=\tfrac12\bigl((\xi-i)B+(\xi+i)B^\dagger\bigr).
\]
A block-encoding of \(B\) and its adjoint therefore give a node
normalization bounded by the normalization for \(B\) times
\(\sqrt{1+\xi^2}\). Multiplexing over the quadrature nodes can use
their largest normalization. The worst normalized simulation
argument is thus \(O(N\Lambda h\max_\ell\sqrt{1+\xi_\ell^2})\).
We use the time-independent LCHS and signal-processing results cited
in the main text for the quadrature cutoff and normalized block
approximation. The bound below counts block-encoding queries for one
attempted execution, before any normalization to the successful
physical output.
Restoring the scale multiplies the normalized error by \(s_j\sqrt{Z_j}\).

\paragraph{Gate accounting for preparation and readout.}
Use \(\nu\in\{\mathrm{fit},\mathrm{norm},\mathrm{phase}\}\) to
denote the measurement mode. Let \(g_{U,j}\) bound the gate count of one ansatz call in the
forms required in segment \(j\), including its inverse,
label-controlled form and the additional control for phase
readout. Let \(G_{V,j}^{(\nu)}\) be the per-execution gate
cost of the evolution \(V_{h_j}\) in measurement mode \(\nu\),
including its control when required. Preparation of the combined
Carleman state uses \(N\) label-controlled ansatz calls, one for
each data register, plus \(O(N)\) gates for the labels and their
weights and phases. After evolution, a fidelity circuit uses
one inverse ansatz call on the final data register. In a phase
measurement, the whole sequence is controlled and includes
the inverse ansatz and a label flip. The bound \(g_{U,j}\) and
the corresponding \(G_{V,j}^{(\nu)}\) include that control
cost. Each phase execution uses one extra readout qubit, and
any additional control workspace is included in the circuit width.

Let \(R_{j,\nu}\) count attempted executions in mode \(\nu\),
summing over both interference settings for phase. Write
\(R_j=\sum_\nu R_{j,\nu}\) for the total for segment \(j\), counting
a shared norm and fidelity batch once. The total gate count satisfies
\[
 G_{\rm tot}
 =O\left(\sum_{j,\nu} R_{j,\nu}
     \left[G_{V,j}^{(\nu)}+(N+1)g_{U,j}+N\right]\right).
\]
The bound includes state preparation on discarded runs. The estimate treats single-qubit rotations
as elementary gates. Classical optimization and compilation
into a specified hardware gate set are separate costs.

\paragraph{Fixed whole-run confidence.}
Let \(p_*>0\) be a lower bound on the success probability of selecting
the first block on successful
histories. Let \(F_*>0\) be a lower bound on the post-fit fidelity used in the
phase test. Suppose there are at most \(K\) fidelity evaluations per fit
when their additive errors are at most \(\delta_F\). With relative
norm precision \(\eta_r\), phase precision \(\delta_\alpha\), and
overall failure allowance \(\zeta\), the attempted executions per
segment can be capped at order
\[
 R=O\left(\frac{\log(M(K+3)/\zeta)}{p_*}
 \left[\frac{K}{\delta_F^2}+\frac1{\eta_r^2}
                      +\frac1{F_*\delta_\alpha^2}\right]\right).
\]
Take the three precision parameters in \((0,1]\), and set
\(\zeta_{\rm est}=\zeta/[2M(K+3)]\) for \(0<\zeta<1\).
For a fidelity query, use
\(m=\lceil\log(2/\zeta_{\rm est})/(2\delta_F^2)\rceil\) retained outcomes.
Hoeffding bounds the conditional error probability by \(\zeta_{\rm est}\).
With \(R_F\ge\max\{2m,8\log(1/\zeta_{\rm est})\}/p_*\) attempts, the mean
success count is at least \(2m\) and its Chernoff lower tail
bounds the probability of fewer than \(m\) successes by \(\zeta_{\rm est}\).
For the norm, \(R_r\ge3\log(2/\zeta_{\rm est})/(p_*\eta_r^2)\) attempts
bound the relative error in \(p_j\) by \(\eta_r\) except with
probability \(\zeta_{\rm est}\). The same relative bound holds for the
restored norm by \(|\sqrt{x}-1|\le |x-1|\) for \(x\ge0\).

For phase, estimate each quadrature of \(z_j\) to additive
precision \(\delta_\alpha\sqrt{p_*F_*}/(2\sqrt2)\).
Hoeffding for outcomes in \([-1,1]\) uses
\(O(\log(1/\zeta_{\rm est})/(p_*F_*\delta_\alpha^2))\) attempts per
quadrature. If both estimates meet their tolerances, their complex
error is at most \(\delta_\alpha|z_j|/2\). The angle between
\(z_j\) and its estimate is then at most
\(\arcsin(\delta_\alpha/2)\le\delta_\alpha\).
Condition on each previous successful history before drawing
fresh samples. The probability of a first estimation failure is
at most \(2\zeta_{\rm est}\) per fidelity query and \(\zeta_{\rm est}\) per norm or
quadrature estimate. Summing these bounds over the capped queries
gives a total probability at most \(\zeta\). Successful fitting
continues to require the stated optimizer guarantee at the chosen
precision.

For an estimate before simulation, bound the incoming norm by
\(r_{\rm in}\) and the circuit scale by \(s_{\max}\). Then
\(Z_j\le Z_{\max}=\sum_{k=1}^N r_{\rm in}^{2k}\), and a uniform
physical circuit-error allowance \(\epsilon_{\rm circ}\) is
met at normalized precision \(\epsilon_{\rm ev}\le
\epsilon_{\rm circ}/(s_{\max}\sqrt{Z_{\max}})\).
A uniform positive lower bound \(r_{\min}\) on the restored
physical endpoint norm gives \(p_*\ge
r_{\min}^2/(s_{\max}^2 Z_{\max})\) when \(p_*\) is taken as the
infimum of the acceptance probabilities. Such a bound can
also be obtained from an exact-flow norm lower bound by
subtracting the uniform truncation and circuit allowances.
The remaining sampling inputs are the fidelity guarantee
and the optimizer evaluation cap.

The query count sums per-execution cost over all attempts:
\[
 Q_{\mathrm{tot}}=O\left(\sum_j q_jR_j\right).
\]
For time-independent LCHS with kernel parameter \(1/2\),
\(q_j=O(N\Lambda h_j \mathcal L_j^2+\mathcal L_j)\), with
\(\mathcal L_j=\log(1/\epsilon_{{\rm ev},j})\) for normalized block error.
With \(R_j\le R\) and common \(\mathcal L_j=\mathcal L\), this sum is bounded by
\(O(R(N\Lambda T \mathcal L^2+M\mathcal L))\), since \(\sum_j h_j=T\).
Write \(a_{\mathrm{or}}\) for the number of reusable coefficient-oracle
workspace qubits. For \(d=2^n\) and \(J\) quadrature nodes the peak width is
\(N(n+1)+a_{\mathrm{or}}+O(N+\log(2J))+1\).
The feedback loop adds repeated executions and classical
optimization. A fixed per-segment attempt cap gives linear cost
in \(M\), whereas the stated fixed-whole-run confidence allocation
gives \(O(M\log(M+2))\) under uniform per-run assumptions. Generic
fidelity precision \(\delta_F=\Theta(\epsilon_{\rm loc}^2)\)
contributes an inverse fourth power of \(\epsilon_{\rm loc}\).

The Lean archive checks the contraction and endpoint implications
under formalized hypotheses and the aggregation of per-execution
and per-segment cost caps. The external LCHS and concentration bounds,
the optimizer guarantee, and the numerical map margin are inputs
to the respective estimates.
\section{Cascade protocols and error allowances}\label{sec:S7}
\paragraph{Cascade model and evolution.}
Use \(d=1024\), \(x_i=(i-1)/d\), \(w_i=e^{-2(i-1)/(d-1)}\) and
\(s_i=10w_i/\sum_k w_k\). The model is
\begin{equation}
  \dot u_i=s_i-g_i u_i-\beta_i u_i u_{i+1}
                   +\delta_i u_{i-2}u_{i-1},
  \label{eq:cascade-model}
\end{equation}
with out-of-range terms omitted,
\(g_i=0.10(1+\log i/\log d)\),
\(\beta_i=0.10(1+\log(i+2)/\log d)\), and
\(\delta_i=0.05(1+\log i/\log d)\). Set
\(u_i(0)=(51.2/d)[1+0.25\cos(2\pi x_i)+0.15\sin(14\pi x_i)]\).

Compute the horizon on the augmented state \((1,\bu_j)\), putting
the source in the linear operator. To evaluate the first block
without forming all tensor powers, write \(\mathbf s=(s_i)_{i=1}^d\)
and define the bilinear operator by
\(\mathcal Q(x,y)_i=-\beta_i x_i y_{i+1}+\delta_i x_{i-2}y_{i-1}\),
with the same zero extension at the boundary. For the numerical
incoming state \(\bu_j\) and segment length \(h_j\), take
\(G=\operatorname{diag}(g_i)\), integrate
\(\dot{\bv}_1=\mathbf s-G\bv_1\) from \(\bv_1(0)=\bu_j\) and
\(\dot{\bv}_k=-G\bv_k+\sum_{p=1}^{k-1}\mathcal Q(\bv_p,\bv_{k-p})\)
from \(\bv_k(0)=0\), for \(2\le k\le5\). The endpoint is \(\sum_{k=1}^5\bv_k(h_j)\).
The eighth-order Dormand--Prince method (DOP853) integrates this
recurrence and the direct ODE reference
with relative and absolute tolerances \(2\times10^{-12}\) and
\(2\times10^{-14}\). The norms, signs and overlaps used in the
noiseless cascade are computed directly.

\paragraph{Fitting and transfer.}
The ten-qubit circuit has \(L\) even- and odd-bond controlled-NOT (CNOT) layers
and \(L+1\) trainable \(R_y\) layers. CNOT directions reverse
after each pair. Calibrate each depth on the known initial state
using the best of three seeded perturbations of a product
initialization. We optimize with limited-memory Broyden--Fletcher--Goldfarb--Shanno
with bounds (L-BFGS-B) using exact overlaps and gradients.
On common full-vector restart targets, the depth sweep uses warm
starts and a 1,000-iteration cap. No depth meets \(10^{-6}\)
at every checkpoint, so subsequent tests use \(L=32\).
For the 2,000-iteration comparison, fixed seeds reuse the
calibrated angles and warm seeds use the previous final fit.
Record the first hit at \(10^{-5}\), with zero iterations
if the seed qualifies.

In the closed loop, both runs start from the exact initial
vector and recompute their own horizons. The full-vector run restarts
from the truncated first block. The fitted run stops at the
first hit or 2,000 iterations, restores the exact norm and sign
of the real overlap, and feeds the reconstructed vector back.
We score relative ODE error at samples within segments and on
both sides of each transfer. Fig.~\mainref{fig:closed-loop-restart} of the main text
marks the outgoing fitted states.

\paragraph{Cascade truncation and fit.}
Scale the incoming state and the constant source by a formal variable
\(z\) and solve the affine linear problem for coefficient \(v_1\).
Higher coefficients obey the degree recurrence in the opening
paragraph of this section. The same
scaling is obtained by multiplying the augmented initial vector
\((1,v)\) by \(z\) and treating the source as linear in the constant
coordinate. For the product ordering in Eq.~\eqref{eq:cascade-model}, set \(K=\max_i\beta_i+\max_i\delta_i\).
Each of its two products is a pointwise product with shifted
indices. Consequently
\(\norm{\mathcal Q(x,y)}_\infty\le K\norm x_\infty\norm y_\infty\)
and
\(\norm{\mathcal Q(x,y)}_2\le K\norm x_\infty\norm y_2\).
Use the same zero extension at the boundary as the model.
With \(W,V\) bounding the infinity and Euclidean norms of \(v_1\),
and \(e^{-Gt}\) nonexpansive in both norms, induction on the recurrence gives
\[
 \norm{v_k(t)}_\infty\le W(KWt)^{k-1},\qquad
 \norm{v_k(t)}_2\le V(KWt)^{k-1}.
\]
Indeed, the sum of \(k-1\) products in degree \(k\) supplies the
factor \(k-1\) canceled by integrating \(s^{k-2}\).
The geometric tail and finite geometric sum at the segment length
give \(C_j\) and \(\bar r_j\), respectively. The fit allowance then
uses the phase-aligned distance and the exact norm and sign used in
the cascade calculation.

\paragraph{Jacobian and relative error bound.}
We bound the reference trajectory in a box \(0\le u_i\le U_i\)
containing the initial state. At a lower face the vector field is
nonnegative, and at an upper face it is at most
\(s_i-g_iU_i+\delta_iU_{i-2}U_{i-1}\), with the omitted-index
convention of the model. Choosing \(U\) so this expression is
nonpositive gives forward invariance by the inward-pointing box
criterion for locally Lipschitz fields. The enclosure iteration
starts with the constant upper endpoint \(0.25\) and updates each
coordinate by the minimum of its current value and
\(\max\{u_i(0),(s_i+\delta_iU_{i-2}U_{i-1})/g_i\}\).
The initial endpoint satisfies the face inequalities, and each
update preserves them because the incoming gain is monotone in
the nonnegative upper endpoints.

Let \(J(u)\) be the Jacobian of Eq.~\eqref{eq:cascade-model} and set
\(J_{\rm H}(u)=(J(u)+J(u)^\dagger)/2\). On the invariant box, bound
each diagonal entry of \(J_{\rm H}\) from above and each off-diagonal
magnitude by taking the extremes of the corresponding affine entry
over the box. The maximum over rows of the diagonal upper bound plus
the sum of the off-diagonal bounds gives a uniform logarithmic-norm
bound by Gershgorin's theorem. A perturbation \(e\) changes the Jacobian
action on \(w\) by \(A_2(e\otimes w+w\otimes e)\), with operator
norm at most \(2\norm{A_2}_2\norm e_2\). The change in the
largest Hermitian Rayleigh quotient is therefore at most
\(2\norm{A_2}_2\sigma\) in the tube of radius \(\sigma\). We use \(\sigma=0.15\) for the fitted restart.
For the vector of upper endpoints \(U\) of the invariant box, take
\(W=\|U\|_\infty+\sigma\), \(V=\|U\|_2+\sigma\), and \(q_j=KWh_j\).
These choices also bound the affine evolution \(v_1\) from incoming
states in the tube. Indeed, the affine flow preserves the box and
its diagonal linear part is nonexpansive in both norms.
The degree recurrence gives \(C_j=Vq_j^N/(1-q_j)\) for \(q_j<1\)
and bounds the endpoint norm by
\(\bar r_j=V\sum_{k=0}^{N-1}q_j^k\).
Let \(F_j\) be the squared overlap of the normalized target and fit.
With exact norm and sign, a target of norm \(r\) and its phase-aligned fit differ in
Euclidean norm by \(r\sqrt{2(1-\sqrt{F_j})}\). Thus the
infidelity threshold \(\eta=10^{-5}\) used in
Fig.~\mainref{fig:closed-loop-restart} of the main text gives
\(D_j^{\rm tr}=\bar r_j\sqrt{2(1-\sqrt{1-\eta})}\) in the trajectory
bound. Fig.~\mainref{fig:closed-loop-restart} applies the scalar recurrence of Theorem~\mainref{thm:conditional-global-error} with
\(B_0=0\) and
\[
 B_{j+1}=L(t_j,t_{j+1})B_j+C_j+D_j^{\rm tr} .
\]
The same local allowance and tube checks as in Theorem~\mainref{thm:conditional-global-error} apply.
The quantity plotted on the fitted run's grid is
\(B_j/\norm{\bu(t_j)}_2\). The experiment uses a classical
recurrence, so the circuit error term is zero. Numerical
integration error lies outside both cascade bounds.

\paragraph{Componentwise bound for the cascade.}
The physical first-block map at a given step is a polynomial of
degree at most five, with a constant contribution from the
source. To apply Theorem~\mainref{thm:component}, write \(x=\bu(t_j)\), \(h=h_j\),
and \(X=\mathbf X_j\). Write \(\mathcal Q_+\) for the bilinear
operator formed by taking the magnitudes of the coefficients of
\(\mathcal Q\). Let \(a_1\) be the entrywise maximum of the
magnitudes of the affine degree-one trajectory at \(0\) and
\(h\), and set \(b_1=X\). Each degree-one reference coordinate
varies monotonically on the step, so \(a_1\) bounds its magnitude
throughout. The contribution from the incoming perturbation
at time \(s\) is bounded by \(e^{-Gs}X\).
For \(2\le k\le5\), form
\begin{align*}
 a_k &= \frac{1}{k-1}\sum_{p=1}^{k-1}\mathcal Q_+(a_p,a_{k-p}),\\
 b_k &= \frac{1}{k-1}\sum_{p=1}^{k-1}
 \bigl[\mathcal Q_+(a_p,b_{k-p})+\mathcal Q_+(b_p,a_{k-p})
             +\mathcal Q_+(b_p,b_{k-p})\bigr].
\end{align*}
The degree-\(k\) reference term is bounded by \(s^{k-1}a_k\).
Expanding each bilinear product after adding a perturbation
groups all terms with at least one perturbation factor into
the second recurrence. Taking coefficient magnitudes before
adding and integrating \(s^{k-2}\) with the nonexpansive
diagonal propagator gives \(s^{k-1}b_k\). Thus the propagation
term in Theorem~\mainref{thm:component} is bounded by
\[
 e^{-Gh}X+\sum_{k=2}^5 h^{k-1}b_k.
\]
Let \(w=\|a_1\|_\infty\) and \(q=Kwh<1\). Applying the geometric
tail at the reference input gives the coordinate defect
allowance \(wq^5/(1-q)\) in each component. Add this allowance,
the propagation bound, and the coordinate transfer vector
to form \(\mathbf X_{j+1}\).

For the green curve in Fig.~\mainref{fig:closed-loop-restart} of the main text, set the transfer vector to
the entrywise magnitude of the difference between the fitted
record and the realized first block. The check uses the recorded
transfers on the plotted grid and normalizes \(\|\mathbf X_j\|_2\)
by the ODE reference norm. The resulting bound is \(1.80\%\)
at \(T=20\). Using \(D_j^{\rm tr}\mathbf1\) from the prescribed Euclidean
allowance alone gives \(94.49\%\) there, because this entrywise
allocation charges the full allowance to every coordinate.
Theorem~\mainref{thm:conditional-global-error} uses \(D_j^{\rm tr}\) directly in Euclidean norm and gives
a bound of \(6.29\%\) with the prescribed local budgets on the
recorded fitted-run step grid.

\begin{table}[!htbp]
\centering
\small
\begin{tabular}{@{}p{0.19\linewidth}p{0.37\linewidth}p{0.37\linewidth}@{}}
\hline
 & \textbf{Two components (Fig.~\mainref{fig:circuit-restart})} &
 \textbf{Cascade (Fig.~\mainref{fig:closed-loop-restart})}\\
\hline
Evolution and grid &
Order two, gate-level statevectors, 192 steps of length \(0.0625\) to \(T=12\). &
Order five, classical recurrence, 14 segments to \(T=20\). Steps use 75\% of the local horizon, with a shortened final step.\\[0.5ex]
Evolution error &
Reference defect of the extracted map, including truncation and circuit approximation. A \(2\times10^{-10}\) spectral map margin and \(5\times10^{-10}\) slack per coordinate enter the recurrence. &
Truncation allowance \(C_j=Vq_j^N/(1-q_j)\). No separate numerical integration allowance enters the plotted budget.\\[0.5ex]
Transfer error &
Prescribed Euclidean allowance \(10^{-3}\) per restart. The simulated readout uses exact probabilities and amplitudes. &
Infidelity allowance \(10^{-5}\), converted to \(D_j^{\rm tr}\) as above. Norm and sign are computed directly from the numerical target.\\[0.5ex]
Propagation &
Componentwise map recurrence (Section~\ref{sec:S5}), with incoming states checked against the radius-\(0.12\) neighborhood. &
Logarithmic-norm recurrence on the fitted grid, with radius \(0.15\). The plotted bound is relative to the reference norm.\\
\hline
\end{tabular}
\caption{Inputs to the two-component componentwise certificate and the cascade scalar certificate. Figure numbers refer to the main text.}
\label{tab:certificate-inputs}
\end{table}

\paragraph{System-size sweep and accepted-shot comparison.}
\label{sec:shot-comparison}
Use \(d=2^m\) for \(m=2,\ldots,14\), with the dynamics in Eq.~\eqref{eq:cascade-model} and the source
and initial profile specified alongside it. For each \(d\), construct a
common checkpoint sequence by restarting the order-five recurrence
from its full first block and using steps at \(75\%\) of the local
Carleman horizon, shortening the final step to reach \(T=20\).
The three reconstructions use the same normalized first blocks
as targets. The circuit uses \(m\) data qubits, four alternating
CNOT layers and five layers of \(R_y\) rotations with \(5m\) angles.
Calibrate on the known initial state by running exact-gradient
L-BFGS-B for up to 100 iterations from product-state angles with
a seeded Gaussian perturbation of standard deviation \(0.05\)
radians. The exact-overlap and parameter-shift fits start from
the same calibration. At later checkpoints, each uses its own
previously selected angles. The exact-overlap reference uses
L-BFGS-B with a cap of 200 iterations per checkpoint.

At accepted-shot budget \(S\in\{10^3,10^4,10^5\}\), simulate the
overlap counts as binomial samples with the conditional fidelity
probability in Methods M1 of the main text. One layer update needs \(2m\) measurement
settings. For each active angle, estimate the derivative of
infidelity as half the difference of the mean losses at shifts
of \(+\pi/2\) and \(-\pi/2\). The first update and every fourth
update thereafter visit the final rotation layer. Other updates
visit the remaining layers in shuffled sweeps. The gain at update
\(k=0,1,\ldots\) is \(0.60(1+k/120)^{-0.60}\), and the Euclidean
update length is capped at \(0.10\).

Reserve \(10\%\) of the shots for candidate selection. Of the
\(S_{\rm train}=0.9S\) training shots, require at least
\[
 b_{\min}=\min\!\left(128,\left\lfloor\frac{S_{\rm train}}{2m}\right\rfloor\right)
\]
per setting so that the smallest budget can fund a complete layer
update. The update count is
\(K=\min(180,\lfloor S_{\rm train}/(2m b_{\min})\rfloor)\).
Each of the \(2mK\) settings receives
\(\lfloor S_{\rm train}/(2mK)\rfloor\) shots, with one additional shot
assigned to each of the first \(S_{\rm train}\bmod (2mK)\) settings.
The \(10^3\) budget funds one layer update at each tested size.
Split the selection budget equally between the incoming angles and
the mean of the last \(\max(1,\lfloor K/5\rfloor)\) update iterates.
Retain the incoming angles on ties.

For tomography, draw \(S\) computational-basis outcomes and
estimate the nonnegative amplitudes as
\(\sqrt{(n_i+d\,p_i^{\mathrm{prev}})/(S+d)}\), where \(n_i\) is the
count for coordinate \(i\) and \(p_i^{\mathrm{prev}}\) is its prior
probability. Use the known initial probabilities
for the first prior and the previous smoothed estimate thereafter.
The comparison uses eight independent repetitions per size and
finite-shot budget. Both protocols receive \(S\) accepted shots at each checkpoint. The
fitting budget includes all fidelity probes and candidate comparisons.

At every checkpoint with a follow-on segment, choose the overall
sign by overlap with the positive uniform state, restore the same
exact target norm and propagate on the next full-vector restart interval.
Evaluate the relative Euclidean error at its endpoint against
the direct ODE solution from the original initial state. The
reconstructions do not alter the checkpoint targets. Fig.~\mainref{fig:accepted-shots} of the main text
pools the checkpoint--repetition pairs at each finite-shot budget
and the checkpoints alone for the exact-overlap reference.
The adaptive grid gives 96 eligible checkpoints at \(d=4\)
and six at \(d=16{,}384\). The interval grid and checkpoints
are shared by all methods at a given size.

At \(d=16{,}384\), the median endpoint errors at
\(10^3,10^4,10^5\) shots are \(20.65\%,11.66\%,4.32\%\) for
parameter-shift fitting and \(24.18\%,17.23\%,9.85\%\) for
positivity-aware tomography. A \(15\%\) median-error target is
therefore reached at the tested budgets \(10^4\) and \(10^5\),
respectively. This comparison uses the lowest sampled budget
meeting the target for each method.

\section{Proofs of the checkpoint bounds}\label{sec:S8}

\paragraph{Scalar ODE-flow bound (Theorem~\mainref{thm:conditional-global-error}).}
Write \(\mathbf x(t)=\mathbf u(t)\) for the reference solution and
\(\mathbf y(t)=\Phi_{t-t_j}(\mathbf u_j)\) for the exact solution
starting from the computed checkpoint. Let
\(\mathbf w(t)=\mathbf y(t)-\mathbf x(t)\), and let \(J\)
be the Jacobian of the ODE vector field. If
\(\|\mathbf w(t)\|_2<\sigma\), the line from \(\mathbf x(t)\) to
\(\mathbf y(t)\) lies inside the tube at time \(t\). Hence
\[
 \dot{\mathbf w}(t)
 =\int_0^1 J(\mathbf x(t)+a\mathbf w(t))\mathbf w(t)\,da,
 \qquad
 \frac{d}{dt}\|\mathbf w(t)\|_2^2
 \le 2\ell(t)\|\mathbf w(t)\|_2^2.
\]
Assume the checkpoint error is bounded by \(B_j\). Before any
exit from the tube, multiply the differential inequality by
\(\exp(-2\int_{t_j}^t\ell(s)\,ds)\). The resulting product
with \(\|\mathbf w(t)\|_2^2\) is absolutely continuous and has
nonpositive derivative almost everywhere, so
\(\|\mathbf w(t)\|_2\le L(t_j,t)B_j\). At a first exit,
continuity would give \(\|\mathbf w(t)\|_2=\sigma\), contrary to
\(B_j\sup_{t_j\le t\le t_{j+1}}L(t_j,t)<\sigma\). The comparison
solution also extends to the end of the segment. If its maximal
interval ended earlier, it would remain in the compact tube
around the continuous reference trajectory, so the finite-dimensional
ODE continuation theorem for locally Lipschitz vector fields would
extend it. At the endpoint the triangle inequality gives
\[
 \|\mathbf u_{j+1}-\mathbf u(t_{j+1})\|_2
 \le \varepsilon_j+L(t_j,t_{j+1})B_j=B_{j+1}.
\]
Induction starts at \(B_0=0\) because the initial states agree.

Let \(G_j\) be the event that the local allowance for segment \(j\)
holds. The probability of a first failure at segment \(j\) is
\(\Pr(\bigcap_{i<j}G_i)\Pr(G_j^c\mid \bigcap_{i<j}G_i)\) when
the conditioning event has positive probability, and is zero otherwise.
It is therefore at most \(\zeta_j\). Summing over the disjoint
first-failure events gives the stated confidence bound when the tube
checks hold along successful histories.

\paragraph{Componentwise map bound (Theorem~\mainref{thm:component}).}
Write \(\mathbf x_j=\mathbf u(t_j)\) and
\(\mathbf e_j=\mathbf u_j-\mathbf x_j\).
The Taylor expansion of the degree-\(N\) map is exact. To see the
coefficient structure explicitly, a tensor monomial of order \(k\)
with coordinate tuple \(p=(p_1,\ldots,p_k)\) expands as
\[
 \prod_{l=1}^k (x_{p_l}+e_{p_l})-\prod_{l=1}^k x_{p_l}
   =\sum_{\varnothing\ne S\subseteq\{1,\ldots,k\}}
      \prod_{l\in S} e_{p_l}\prod_{l\notin S}x_{p_l}.
\]
In the difference of two evaluations of the map, the constant term
cancels. Grouping the displayed summands by \(|S|=m\) after
multiplication by the map coefficients gives the degree-\(m\) term.
Equivalently, that term is the coefficient of \(z^m\) in
\(\mathcal F_j(\mathbf x_j+z\mathbf e_j)\), hence is
\(D^m\mathcal F_j(\mathbf x_j)[\mathbf e_j,\ldots,\mathbf e_j]/m!\).
Thus
\[
 \mathcal F_j(\mathbf u_j)-\mathcal F_j(\mathbf x_j)
   =\sum_{m=1}^N T_{j,m}\mathbf e_j^{\otimes m}.
\]
Taking entrywise absolute values gives an upper bound by
\(\sum_{m=1}^N |T_{j,m}|\,|\mathbf e_j|^{\otimes m}\).
If \(|\mathbf e_j|\le\mathbf X_j\), the tensor products are
bounded entrywise by \(\mathbf X_j^{\otimes m}\), and multiplication
by \(|T_{j,m}|\) preserves the inequality. The entrywise triangle
inequality with the reference defect and the transfer discrepancy gives
\[
 |\mathbf e_{j+1}|
 \le \mathbf d_j+\boldsymbol\Delta_j+
      \sum_{m=1}^N |T_{j,m}|\,\mathbf X_j^{\otimes m}
 =\mathbf X_{j+1}.
\]
Induction starts with \(\mathbf e_0=\mathbf X_0=\mathbf 0\).
Taking Euclidean norms yields the scalar consequence of the
componentwise bound. For an extracted numerical map, the same proof
applies with the map discrepancy included in the transfer allowance,
provided the incoming state lies in the region on which the discrepancy
is bounded, as in Supplementary Section~\ref{sec:S5}.
\paragraph*{Acknowledgments}
This work was supported by the Russian Science Foundation (RSF), grant No.~25-21-00882, \url{https://rscf.ru/en/project/25-21-00882/}. B.A., Z.S., and I.Z.\ acknowledge affiliation with the Skolkovo Institute of Science and Technology (Skoltech). Q.V.\ acknowledges support from the HSE Basic Research Program (project HSE-BR-2025-021).

\clearpage
\end{document}

\end{document}